\documentclass[runningheads]{llncs}
\usepackage[T1]{fontenc}
\usepackage{newtxtext}
\usepackage{newtxmath}
\usepackage{graphicx}
\usepackage{xcolor}
\usepackage[font=small,labelfont=bf,labelsep=period]{caption}
\usepackage{microtype}
\usepackage{xurl}
\usepackage[hidelinks]{hyperref}

\definecolor{gridgray}{gray}{0.72}
\graphicspath{{figs/}}

\newlength{\cellw}
\newlength{\cellh}
\newcommand{\cell}[1]{%
  {\setlength{\fboxsep}{0pt}\setlength{\fboxrule}{0.4pt}%
   \fcolorbox{gridgray}{white}{\parbox[c][\cellh][c]{\cellw}{\centering
     \includegraphics[width=\dimexpr\cellw-10pt\relax,height=\dimexpr\cellh-10pt\relax,keepaspectratio]{#1}}}}}
\newcommand{\cellrow}[2]{\noindent\cell{#1}\hfill\cell{#2}\par\vspace{5pt}}
\newcommand{\gridsetup}[1]{\setlength{\cellw}{\dimexpr0.5\textwidth-4pt\relax}\setlength{\cellh}{#1}}

\begin{document}

\title{PromptMorph: LLM-Driven Workflow for Text-to-3D Parametric Modeling in Architecture}
\titlerunning{PromptMorph: LLM-Driven Text-to-3D Parametric Modeling}

\author{Styliani (Stella) Salta\inst{1}\orcidID{0009-0009-5842-0247} \and Miltiadis Katsaros\inst{2}}
\authorrunning{S. S. Salta and M. Katsaros}

\institute{National Technical University of Athens, School of Architecture, Athens, GR\\
\email{stellasalta@mail.ntua.gr}
\and
National Technical University of Athens, School of Architecture, Athens, GR}

\maketitle

{\let\thefootnote\relax
\footnotetext{The research work was supported by the Hellenic Foundation for Research and Innovation (HFRI) under the 3rd Call for HFRI PhD Fellowships (Fellowship Number: 5837).}
\footnotetext{This is a preprint of the following chapter: Styliani (Stella) Salta and Miltiadis Katsaros, PromptMorph: LLM-Driven Workflow for Text-to-3D Parametric Modeling in Architecture, published in Formal Methods in Architecture: Proceedings of the 7th International Symposium on Formal Methods in Architecture (7FMA), Porto 2024, edited by Bruno Marques, Catarina Ruivo, David Leite Viana and Jorge Vieira Vaz, 2025, Springer, reproduced with permission of Springer Nature Switzerland AG. The final authenticated version is available online at: \url{http://dx.doi.org/10.1007/978-3-032-02782-5_24}.}}

\begin{abstract}
This paper introduces PromptMorph, an exploratory workflow designed to automate the generation of 3D parametric models in architecture using Large Language Models (LLMs) like chat-GPT, Python and Grasshopper. It bridges natural language and image inputs with computational design, enabling architects and designers to create editable parametric models via Python, without requiring extensive coding expertise. Central to this approach is a novel image-based prompt engineering method, specifically developed for design disciplines, which translates conceptual and visual information into Python-generated parametric geometries.

As an exploratory, design-based methodology, this research serves as a proof of concept, demonstrating that LLMs can effectively translate text or image prompts into 3D parametric models. The workflow investigates the feasibility of integrating these tools, addressing challenges such as debugging and iterative refinement to ensure outputs align with complex design intent while remaining adaptable and editable. However, it also highlights the need for unified integration within design platforms and further advancement in methodologies to streamline and enhance its application.

The framework demonstrates significant potential to enhance iterative design processes by producing accurate and adaptable geometries, reducing manual scripting effort and enabling faster exploration of design alternatives. It supports precise modeling outputs, valuable for later design phases, establishing a foundation for advancing LLM-assisted computational design.

\keywords{AI in Architecture \and Large Language Models (LLMs) \and Text-to-3D Modeling \and Prompt Engineering \and Grasshopper \and Python \and Design Automation \and Computational Design}
\end{abstract}

\section{Introduction}

Artificial Intelligence (AI) has transformed architectural design, offering tools to automate tasks, analyze complex data, and enable creative exploration. Generative AI, particularly Large Language Models (LLMs) like ChatGPT-4, has expanded these possibilities by interpreting natural language and generating actionable outputs. In architecture, LLMs have primarily been applied to augment conceptual design, often through text-to-image applications, enabling rapid visualization of design ideas. However, their potential in computationally demanding workflows---such as parametric modeling within Grasshopper---remains under-explored.

This paper introduces PromptMorph, an exploratory workflow that bridges this gap by using LLMs to translate text or image inputs into functional 3D parametric geometries. Leveraging Python scripting within Grasshopper, this workflow automates the creation of adaptable, parametric models directly from prompts. Unlike existing tools that rely on predefined scripts or limited automation, PromptMorph integrates iterative refinement to ensure outputs align with design intent while remaining dynamic and editable.

Through ten case studies, this study demonstrates how PromptMorph enables the generation of precise parametric geometries, validating its potential to streamline design workflows. By addressing challenges such as debugging and geometric reasoning, this framework establishes a foundation for integrating LLMs into parametric design, moving beyond conceptual visualization to deliver functional 3D geometries. This research highlights the evolving role of AI in architecture, emphasizing its capacity to automate design processes while maintaining control and adaptability.

\section{Background}

\subsection{Artificial Intelligence and LLMs in Architectural Design}

The integration of artificial intelligence (AI) into architectural workflows has significantly reshaped how architects approach design and problem-solving~\cite{r1}. AI's ability to automate repetitive tasks, generate design alternatives, and analyze complex datasets has expanded the possibilities for architectural exploration and innovation beyond the constraints of traditional manual methods~\cite{r2}. Early AI applications focused on optimization and analysis~\cite{r3}, but generative AI has since introduced tools for conceptual ideation and collaboration~\cite{r4}.

Amongst these generative tool, Large Language Models (LLMs) in particular, such as ChatGPT and GPT-4 have gained immense popularity for their ability to interpret and generate human-like text based on user inputs. While initially developed for text-related tasks such as summarization, translation, and conversational AI, LLMs are being increasingly adopted in design fields, including architecture~\cite{r5}. One prominent area of application is in concept design, where LLMs are paired with generative AI tools to create visual outputs from textual prompts~\cite{r6}. These tools allow architects to quickly visualize design ideas, offering an intuitive way to explore creative possibilities early in the design process~\cite{r7}.

Beyond visualizations, LLMs have also been utilized in areas such as project documentation, analyzing and interpreting visual data~\cite{r8} and automating repetitive administrative tasks~\cite{r9}. While these applications demonstrate the potential of LLMs to streamline workflows, their role remains largely utilized in early-stage conceptual tasks. Their integration into more technically demanding areas of architecture, such as scripting and generating 3D models, has only recently begun to be systematically explored~\cite{r10}. However, preliminary experiments suggest that LLMs can support highly sophisticated engineering design tasks, enabling their application in increasingly complex scenarios~\cite{r11}. Consequently, further systematic research is needed to thoroughly investigate how LLMs can effectively enhance parametric modeling workflows and computational design processes.

\subsection{LLMs in Grasshopper}

\begin{figure}[!t]
\centering
\includegraphics[width=0.66\textwidth]{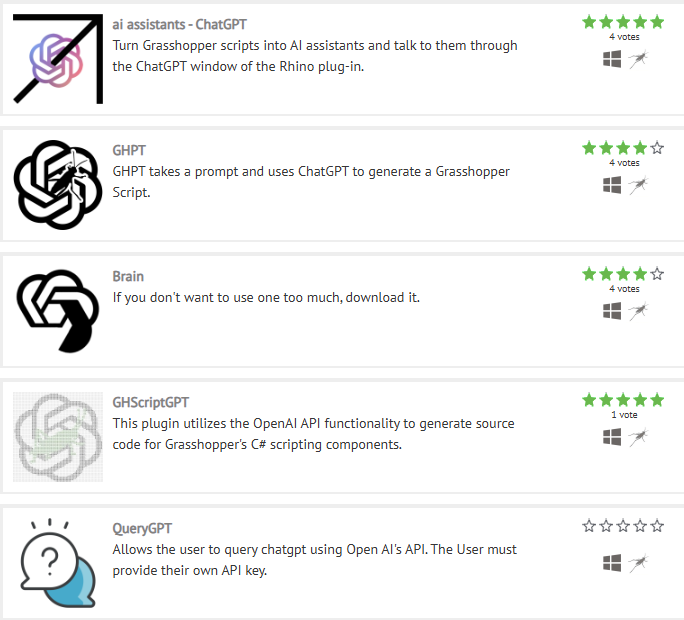}
\caption{GPT-related grasshopper plugins within the Food4Rhino ecosystem -- 30\textsuperscript{th} Oct 2024.}
\label{fig:1}
\end{figure}

To better understand the integration of Large Language Models (LLMs) into Grasshopper workflows, we analyzed plugin trends on the Food4Rhino platform~\cite{r12}, a central repository for computational design tools. As of 30th October 2024, a total of 802 plugins were hosted on the platform, providing a comprehensive view of the current landscape of tools used in computational design. Two visualizations were created to explore this data: one focusing on the overall distribution of plugin downloads and the other comparing the most popular plugins with those incorporating ChatGPT-related functionalities.

\begin{figure}[!t]
\centering
\includegraphics[width=0.92\textwidth]{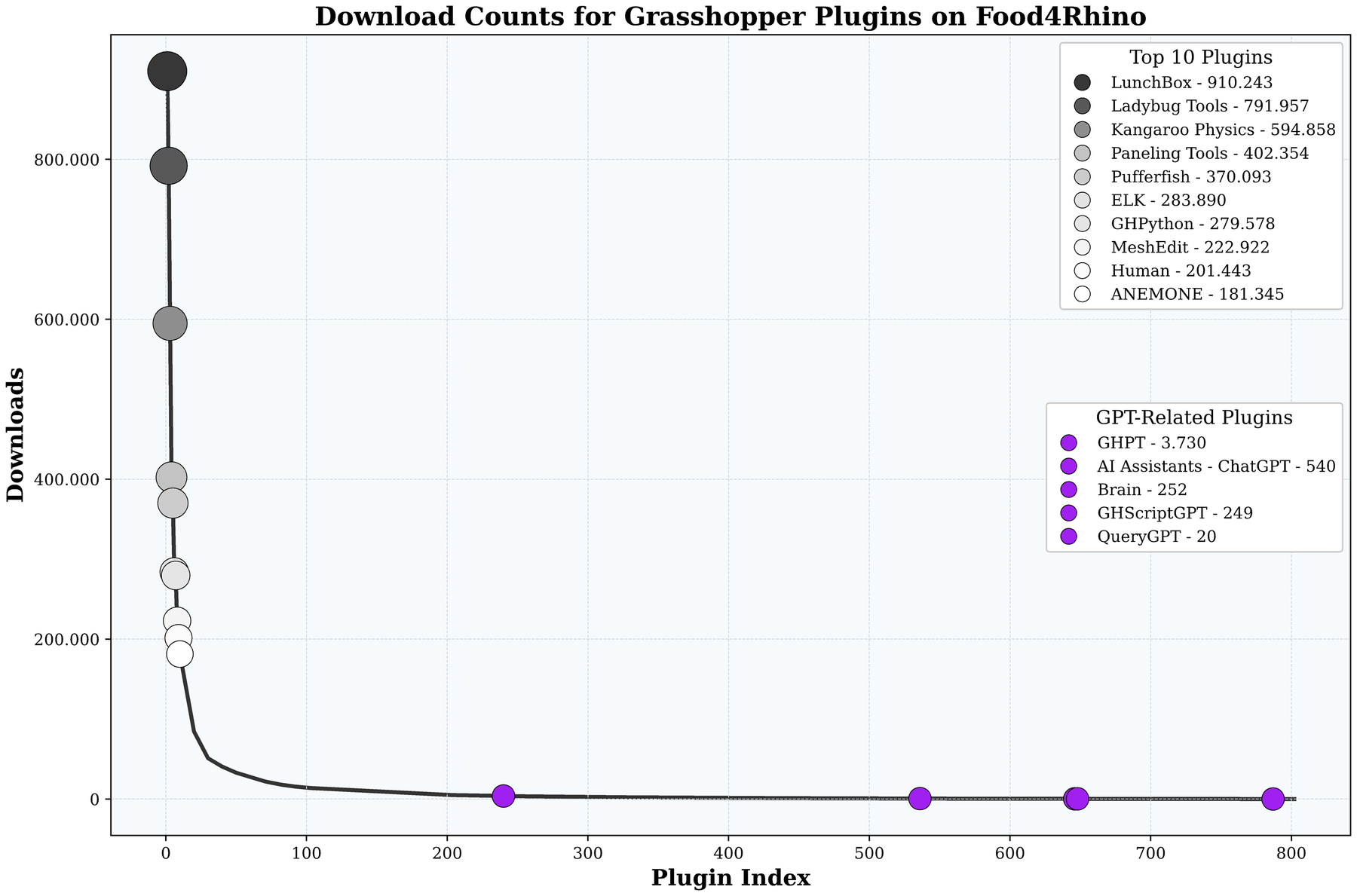}
\caption{Download trends across Grasshopper plugins on the Food4Rhino platform -- 30\textsuperscript{th} Oct 2024.}
\label{fig:2}
\end{figure}

The first plot highlights the download trends across all 802 plugins. The curve exhibits a long-tail distribution, where a small subset of plugins dominates user interest. Notably, the top 10 plugins, including \emph{LunchBox} (910,243 downloads) and \emph{Ladybug Tools} (791,957 downloads), account for a significant portion of total downloads. These tools highlight parametric modeling's important areas while leaving space for niche, emerging plugins catering to specific needs or yet experimental uses (like emerging LLM-based innovations).

\begin{figure}[!t]
\centering
\includegraphics[width=0.92\textwidth]{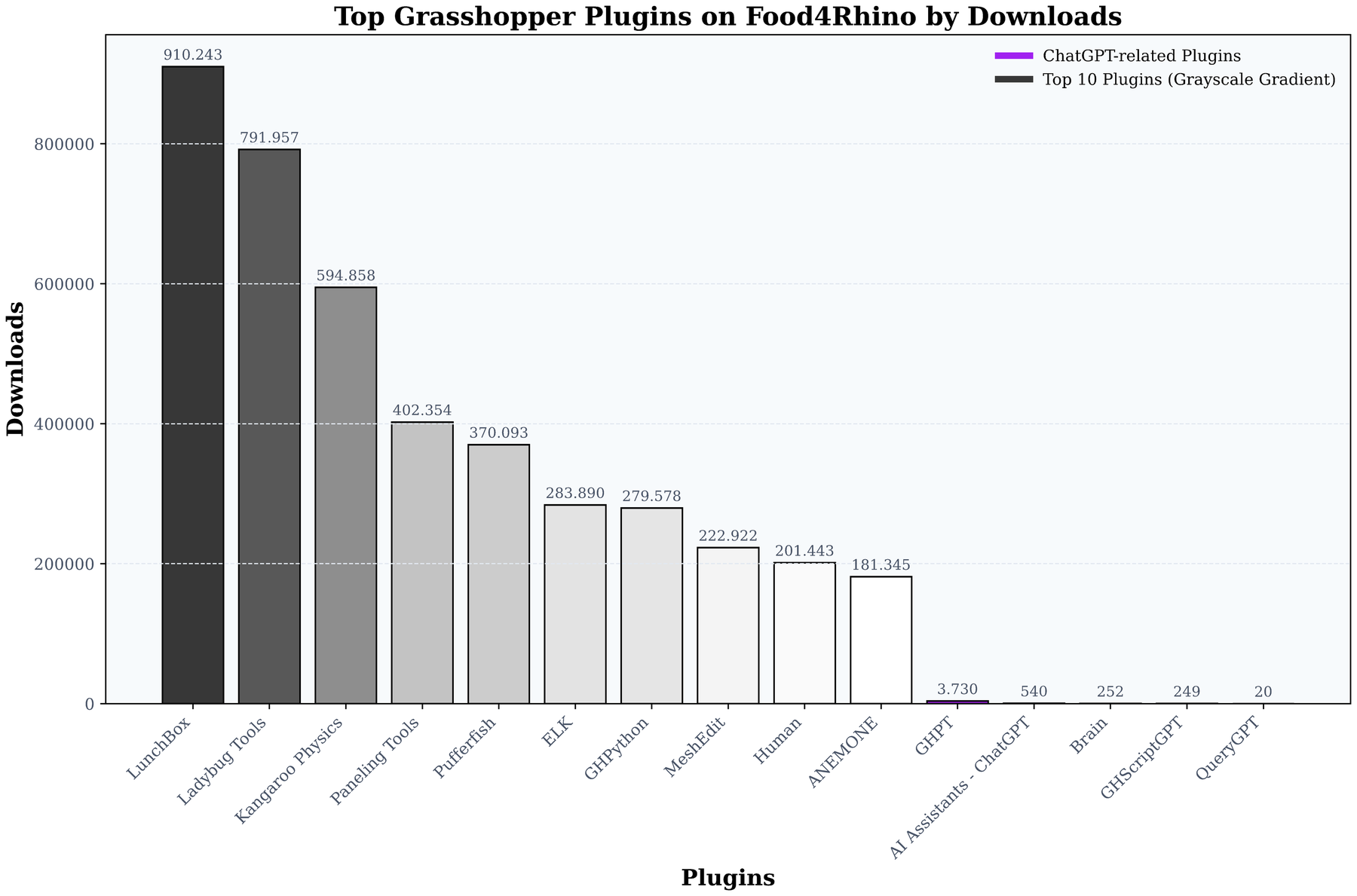}
\caption{Comparison of the top 10 most-downloaded Grasshopper plugins with ChatGPT-related plugins -- 30\textsuperscript{th} Oct 2024.}
\label{fig:3}
\end{figure}

The second plot compares the download counts of the top 10 most-downloaded plugins with five identified ChatGPT-related plugins (\emph{GHPT}~\cite{r13}, \emph{AI Assistants -- ChatGPT}~\cite{r14}, \emph{Brain}~\cite{r15}, \emph{GHScriptGPT}~\cite{r16}, and \emph{QueryGPT}~\cite{r17}). While the most popular tools, such as \emph{LunchBox} and \emph{Ladybug Tools}, have amassed hundreds of thousands of downloads, the ChatGPT-related plugins represent a smaller but emerging category. The presence such plugins, despite their relatively low adoption, signals an emerging interest in leveraging LLMs to enhance computational design. This emergence suggests a rising awareness of the potential benefits LLMs offer in facilitating interaction with parametric workflows and automating script generation.

Therefore, the development of ChatGPT-related plugins marks an important step toward exploring how LLMs can enhance computational design. However, their current niche status highlights the early stage of this integration. As LLMs evolve and their applications become more sophisticated, it will be essential to revisit these trends in future years to evaluate whether the demand for such tools grows, represented a passing trend or a deeper influence on computational workflows. This analysis not only provides a snapshot of current practices but also sets the foundation for tracking how LLMs may continue to shape the field of architectural design.

\subsection{Research Gap}

In the Food4Rhino ecosystem, we identified five ChatGPT-related plugins for Grasshopper, as shown in Figure~\ref{fig:1}, each offering distinct functionalities within computational design workflows. \emph{``AI Assistants -- ChatGPT''} acts as an interface facilitator, allowing users to adjust parameters of pre-uploaded Grasshopper definitions through text or voice commands. While this enhances interactivity, it does not automate the design process, as the user must provide the parametric script beforehand. \emph{``GHPT'',} on the other hand, automates script generation by creating Grasshopper definitions from text inputs, constructing the necessary parametric components for a design task. However, its utility is limited by the lack of control over iterations and debugging, making it challenging to refine the outputs to align closely with user intent. \emph{``Brain''} enables users to adjust pre-existing Grasshopper scripts using natural language instructions, facilitating variations without requiring manual parameter tweaking but still depending on user-developed scripts. \emph{``QueryGPT''} integrates the OpenAI API within Grasshopper for text-related tasks such as translation and summarization but does not significantly impact 3D modeling workflows. Finally, \emph{``GHScriptGPT''} uses the ChatGPT API to generate C\# code for Grasshopper scripting components based on text inputs, enabling users to create parametric components or even 3D geometries. It also provides an iterative debugging interface, making it more versatile than the other plugins.

While these plugins highlight promising advancements in integrating LLMs into computational design, they reveal significant limitations. Most tools focus on facilitating interaction with existing parametric models or automating component sequences generation without robust support for iterative refinements and debugging, essential for aligning outputs with user intent.

To address these challenges, our research proposes \emph{``PromptMorph'',} a workflow that utilizes Python scripting within Grasshopper to explore how parametric 3D models can be automatically generated from text or image prompts using LLMs. Unlike existing tools, which either facilitate adjustments to pre-existing models or automate script creation without refinement, PromptMorph focuses on:

\begin{itemize}
\item Automating the generation of parametric geometries from scratch, creating models that are adaptable, editable, and capable of iterative refinement.
\item Establishing a structured approach to prompt engineering, enabling designers to translate complex design intentions into computational processes through natural language.
\item Bridging the gap between conceptual inputs and executable computational outputs by providing a streamlined workflow that advances parametric modeling practices.
\end{itemize}

Rather than optimizing pre-existing definitions, PromptMorph is centered on creating new parametric scripts to reproduce specific geometries while addressing issues like debugging and misinterpretations through iterative refinement. This approach expands the role of LLMs in computational design workflows, demonstrating how they can be leveraged to automate 3D modeling while maintaining accuracy, adaptability, and control.

\section{Methodology}

Based on the above, the central research question guiding this study is: ``Can Large Language Models (LLMs), such as ChatGPT, be integrated into architectural design workflows and software to effectively automate the generation of 3D models from natural language prompts?''

In essence, this inquiry examines whether LLMs, widely recognized for their ability to generate text and images, can support architectural workflows by producing functional 3D geometries through coding. By generating Python scripts that can be directly implemented in Grasshopper, this study enables the creation of not only static 3D models but also parametric ones. These parametric models are dynamic, adaptable to user-defined parameters, and offer greater versatility, all derived from either text descriptions or image references. To test this hypothesis, the aforementioned exploratory design-based workflow named \emph{``PromptMorph''} has been developed. The name emphasizes the ability to start with a ``prompt''---a textual description---and ``morph'' or translate it into 3D geometry.

\subsection{PromptMorph Workflow}

The PromptMorph workflow consists of a series of structured steps that integrate natural language inputs, AI-driven code generation, and parametric modeling tools to create adaptable 3D models solely from text descriptions or reference images. The process is outlined in five key stages:

\begin{figure}[!ht]
\centering
\includegraphics[width=\textwidth]{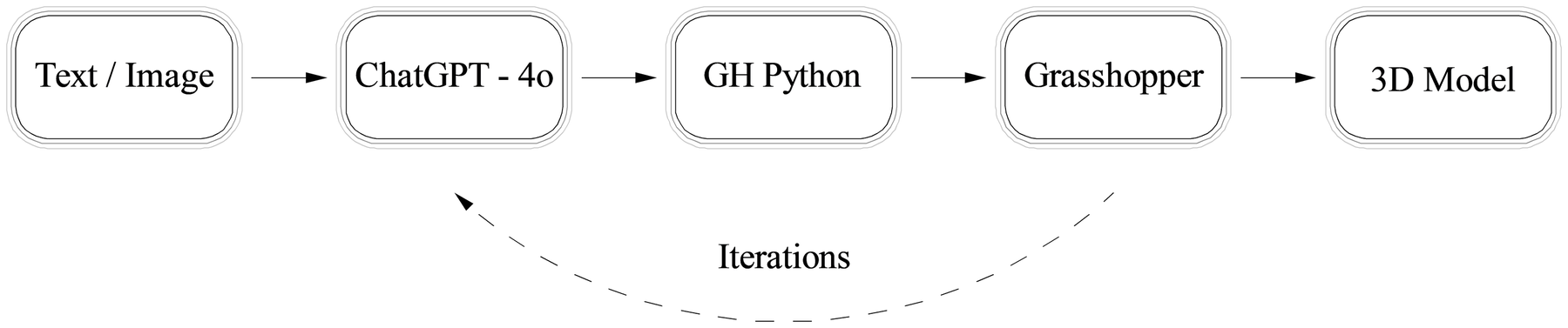}
\caption{PromptMorph workflow steps}
\label{fig:4}
\end{figure}

\subsubsection{1. Input: Image \& Text.}
The workflow begins with the provision of initial inputs in the form of either text descriptions or reference images, which define the desired geometry or conceptual design intent. For example, text inputs might include specific descriptions such as ``Generate a sine wave surface with deformation'', while image inputs can consist of architectural sketches or reference illustrations.

This paper used eight reference geometries as inputs, provided directly as ``image'' prompts from the Algorithmic Aided Design (AAD) book~\cite{r18} -- a guide to algorithmic design, offering grid patterns, deformations and other geometric transformations. These examples were selected to evaluate the method's effectiveness across varying complexities and to illustrate how the PromptMorph workflow successfully translates these image inputs into 3D model outputs.

\subsubsection{2. ChatGPT: AI Interpretation \& Prompt Engineering Techniques.}
ChatGPT-4 is central to the PromptMorph workflow, interpreting inputs and generating actionable outputs. For text-based inputs, it processes natural language prompts into Python code snippets. For image-based inputs, ChatGPT-4 performs visual analysis, extracting geometric principles to guide the coding process. This enables the LLM to autonomously generate a ``prompt'' outlining key geometric characteristics, translating them into executable Python code.

Prompt engineering is a process of crafting specific instructions, or ``prompts,'' to guide the behavior of AI models like ChatGPT. By structuring prompts effectively, users can influence the quality, relevance, and precision of the AI's outputs. This technique has become a cornerstone in utilizing LLMs for diverse applications, as it allows users to leverage the model's capabilities to meet specific needs. To optimize ChatGPT-4's performance in this study, three distinct prompt engineering strategies were employed and presented below. While ``\emph{few-shot learning}'' and ``\emph{chain of thought prompting}'' are commonly used techniques, the ``\emph{image-based prompting}'' method was conceived during the development of the PromptMorph workflow and is particularly well suited to design-based applications.

\paragraph{Image-Based Prompting.}
This approach leverages reference images as implicit prompts, providing a unique way for ChatGPT-4 to handle visual inputs. Instead of explicitly describing the content of the image, the image is input directly into ChatGPT-4, which then analyzes and explains its geometric semantics. The LLM autonomously generates a geometric ``prompt'' that informs the subsequent coding process. As an innovation tailored to the design field, this strategy minimizes user intervention while demonstrating the potential of AI to automate design interpretation efficiently.

\paragraph{Few-Shot Learning.}
Few-shot learning involves pairing simple textual prompts with reference images to guide ChatGPT-4 in generating initial code. For example, an initial prompt for a case study might state: ``Recreate this geometry using Python GH for Grasshopper, using the red dot as attractor point.'' This method provides a straightforward starting point by relying on minimal input to approximate the desired geometry. It is particularly effective for simpler geometries where the LLM requires less contextual information to produce satisfactory outputs.

\paragraph{Chain of Thought Prompting.}
For more complex geometries, an iterative refinement process is employed, known as chain of thought prompting. When the initial outputs deviate from the intended design, step-by-step feedback is provided to adjust the logic, parameters, or functionality of the generated code. This process addresses issues sequentially, ensuring that the code progressively aligns with the design requirements through focused iterations.

\subsubsection{3. Python Code Generation.}
At this step, the interpreted input is transformed into Python scripts specifically designed for the GH Python component in Grasshopper. These scripts are generated based on the structure and logic outlined in the initial prompt provided to ChatGPT-4. The GH Python component is a scripting tool that allows users to directly integrate Python code into parametric modeling workflows, providing access to Rhino's core geometry library and Grasshopper's parametric modeling functions. This enables the creation and manipulation of 3D geometries in a structured, dynamic, and adaptable manner.

The Python scripts generated by ChatGPT-4 are intended to seamlessly integrate with the Grasshopper environment. Once created, these scripts are ready for transfer to Grasshopper, where they serve as the foundation for executing and visualizing parametric models. This step focuses on the generation of executable code, ensuring compatibility with the GH Python component while aligning with the design intent specified in the input.

\subsubsection{4. Grasshopper Execution \& Iterative Refinements.}
Once the Python scripts are generated, they are transferred to Grasshopper by copying and pasting them into the GH Python component. This step involves executing the code, to visualize the output geometry and evaluate its alignment with the intended design. Potential issues may arise, such as bugs preventing the script from running or the geometry not meeting design requirements. These situations require returning to ChatGPT-4 to provide feedback, describe the issues and request an updated version of the code.

This process often undergoes multiple iterations to refine the geometry and address any discrepancies. The workflow begins with the execution of the Python code in Grasshopper, followed by a comparison of the resulting geometry with the design goals or reference input. Observations from this evaluation inform adjustments to the prompt or modifications to parameters, which are communicated back to ChatGPT-4. This iterative loop continues until the final geometry meets the desired specifications, ensuring it is functional, accurate, and parametrically adaptable.

\subsubsection{5. Model Finalization.}
The workflow concludes with the finalization of the 3D model after sufficient iterations have been completed. At this stage, the model is fine-tuned to ensure it is fully adjustable, with parameters that allow for variations in dimensions, forms and other features. The final result is a dynamic and reusable parametric model, offering flexibility for iterative design exploration and practical application.

As presented, the PromptMorph workflow integrates several tools and platforms to streamline the parametric design process. ChatGPT-4 is utilized to generate and refine Python code based on natural language and image-based prompts. Grasshopper serves as the computational platform for running and visualizing the generated scripts, while Rhino 3D provides the modeling environment for seamless visualization and manipulation. Reference materials, such as sketches or conceptual designs, act as the foundation for input image-prompting.

This methodology adopts an exploratory, experimental approach, using iterative cycles to refine outputs while capturing metrics for evaluation. The suggested workflow serves as a proof of concept, exploring the speculative use of LLMs to generate 3D parametric geometry and demonstrate their potential integration into architectural workflows.

\subsection{Metrics Collection}

The iterative process for each case study was systematically documented, capturing detailed logs of prompts, adjustments, observations, and outcomes. To evaluate the capabilities and limitations of the LLM-driven workflow, key metrics were collected and analyzed. These metrics provided a structured basis for assessing the effectiveness of the approach across different case studies:

\begin{itemize}
\item \textbf{Number of Iterations}: Total steps required to achieve the desired outcome.
\item \textbf{Code Execution Success}: Instances of successful versus failed code execution.
\item \textbf{User Input Refinements}: The number of modifications made to improve outputs.
\item \textbf{Accuracy}: The degree of alignment between the final geometry and the reference design.
\item \textbf{Usability}: The extent to which the resulting parametric model allowed for dynamic adjustments.
\end{itemize}

This systematic metrics collection enabled a detailed analysis of the workflow's strengths and limitations, offering insights into how effectively ChatGPT-4 could be leveraged in generating and refining parametric 3D models.

\section{Results}

This study evaluated ten case studies, primarily sourced geometry images from the Algorithmic Aided Design (AAD) book, to investigate the use of ChatGPT-4 in generating parametric 3D models. These case studies encompassed a range of geometric complexities, providing insights into the iterative nature of this process and evaluating the basic metrics.

\subsection{Overview of Case Studies}

\begin{figure}[!p]
\gridsetup{3.75cm}
\cellrow{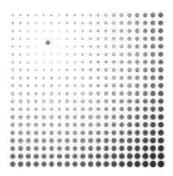}{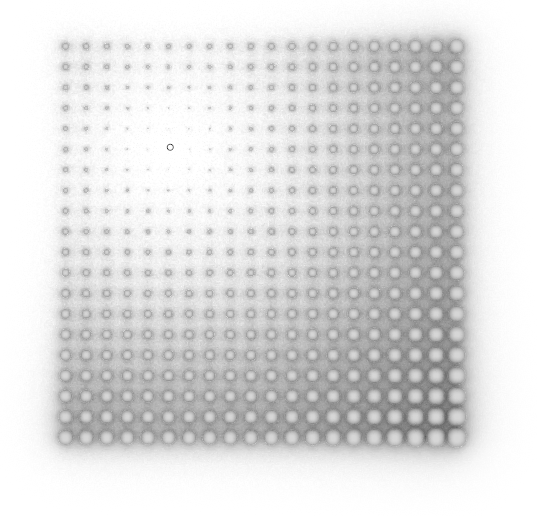}
\cellrow{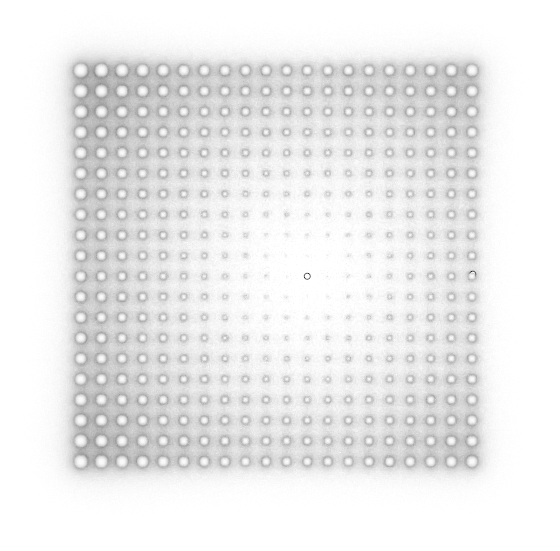}{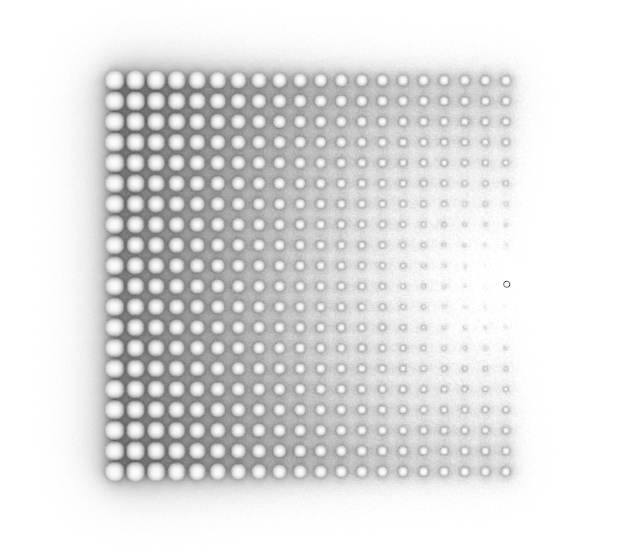}
\caption{\textbf{Case Study 1: Point-Attractor Grid}. (a) Input prompt: reference image from AAD, p. 114 (top-left); (b) Generated 3D model via ChatGPT-4 and Grasshopper Python (top-right); (c, d) Successful variations of the AI produced parametric 3D model (bottom).}
\label{fig:5}
\vspace{0.8em}
\cellrow{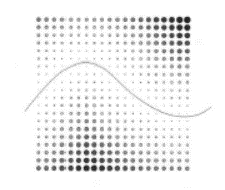}{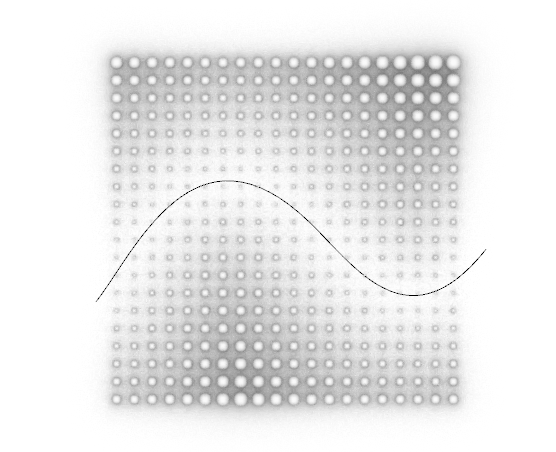}
\cellrow{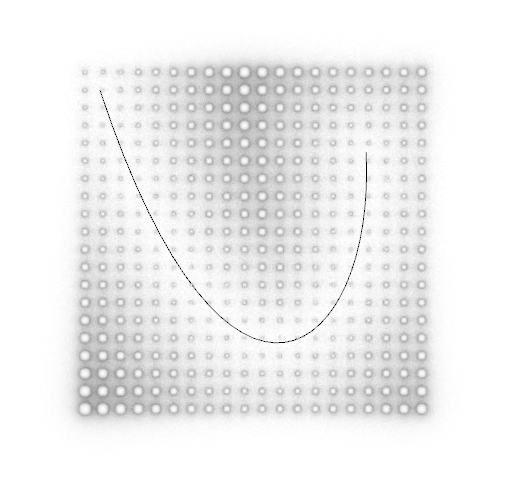}{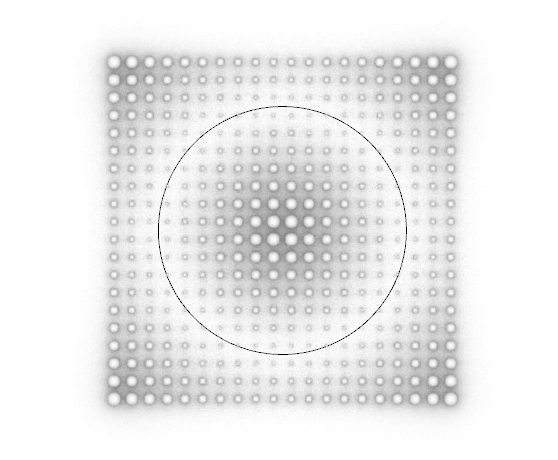}
\caption{\textbf{Case Study 2: Curve-Attractor Grid.} (a) Input prompt: reference image from AAD, p. 115 (top-left); (b) Generated 3D model via ChatGPT-4 and Grasshopper Python (top-right); (c, d) Successful variations of the parametric 3D model (bottom).}
\label{fig:6}
\end{figure}

\begin{figure}[!p]
\gridsetup{3.9cm}
\cellrow{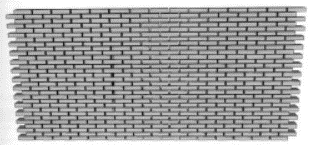}{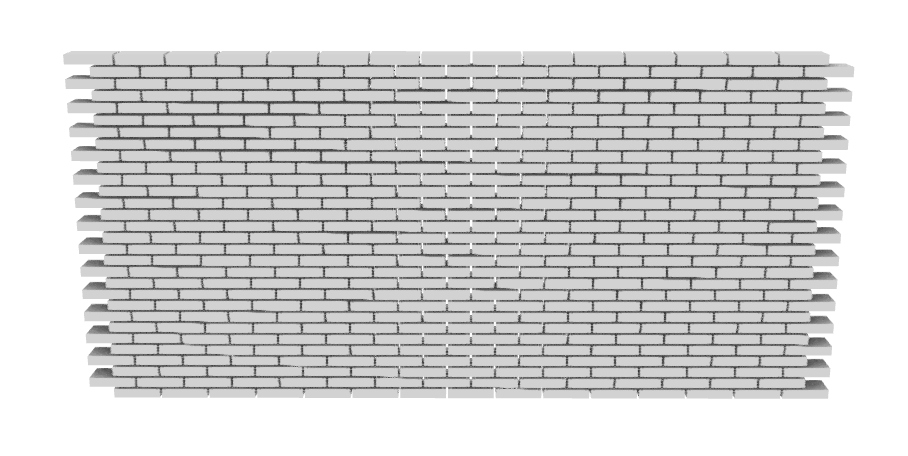}
\cellrow{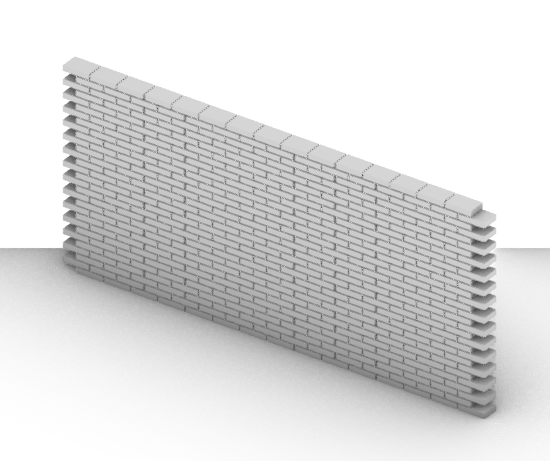}{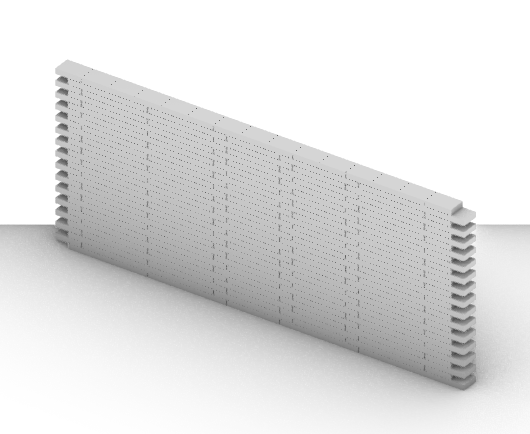}
\cellrow{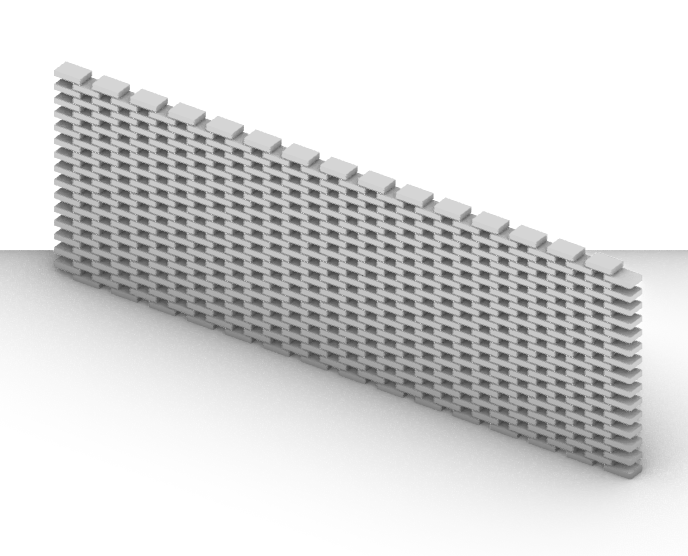}{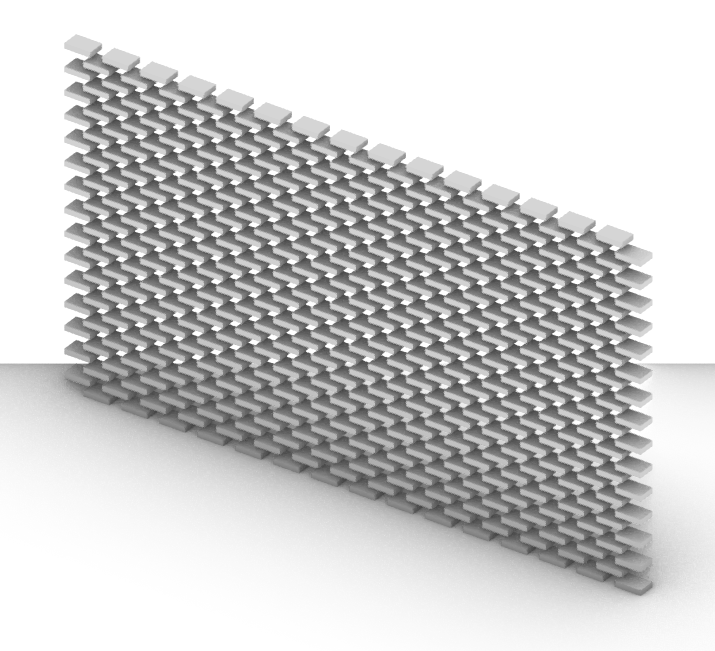}
\caption{\textbf{Case Study 3: Running Bond Tile Pattern.} (a) Input prompt: reference image from \emph{AAD}, p. 207 (top-left); (b) Generated 3D model via ChatGPT-4 and Grasshopper Python (top-right); (c--f) Successful variations of the parametric 3D model (middle and bottom).}
\label{fig:7}
\end{figure}

\begin{figure}[!p]
\gridsetup{3.9cm}
\cellrow{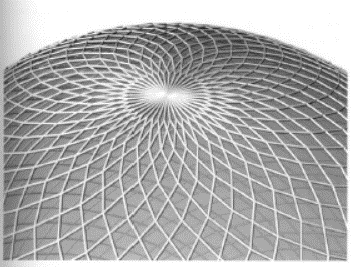}{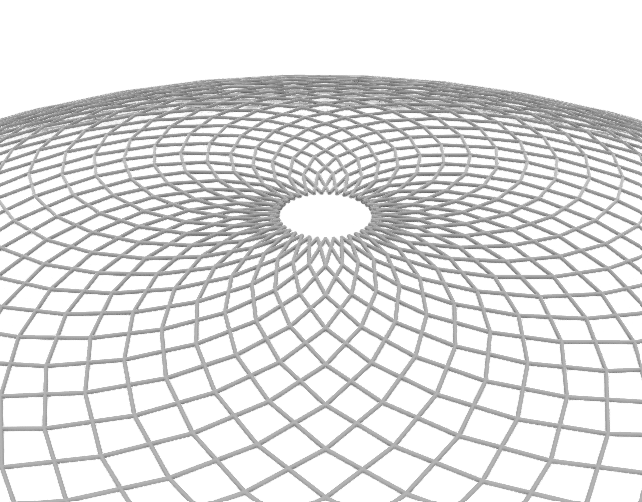}
\cellrow{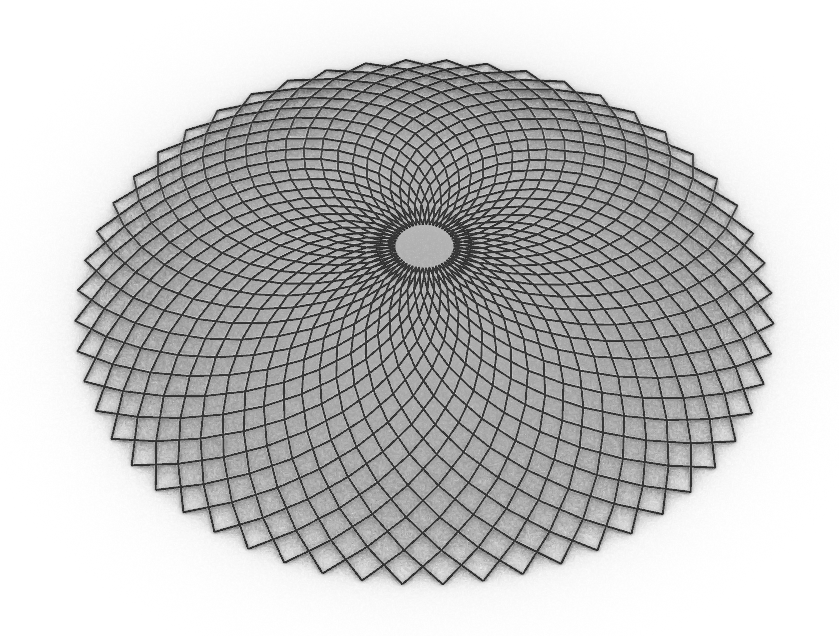}{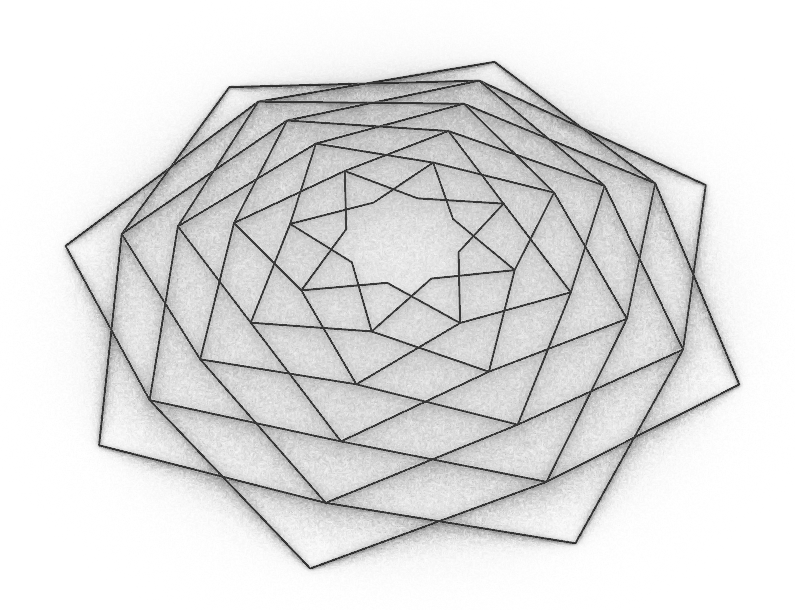}
\cellrow{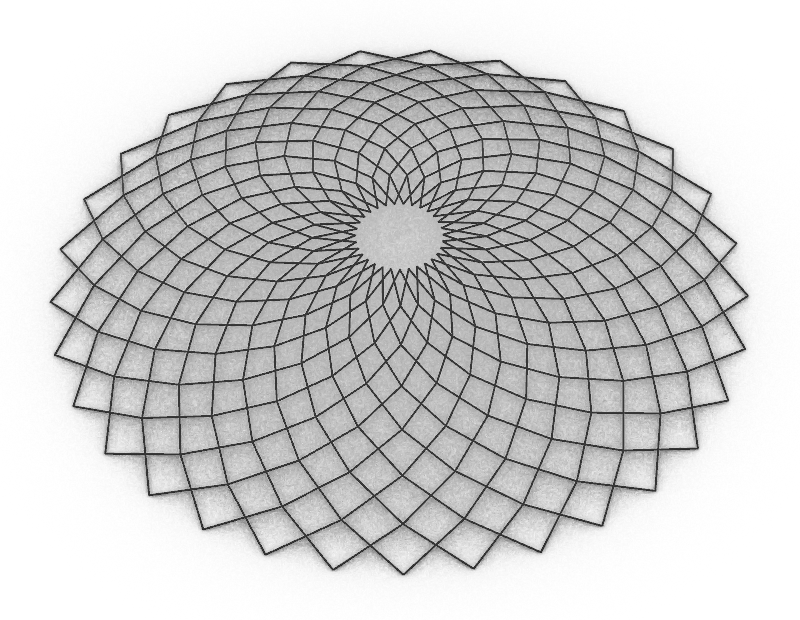}{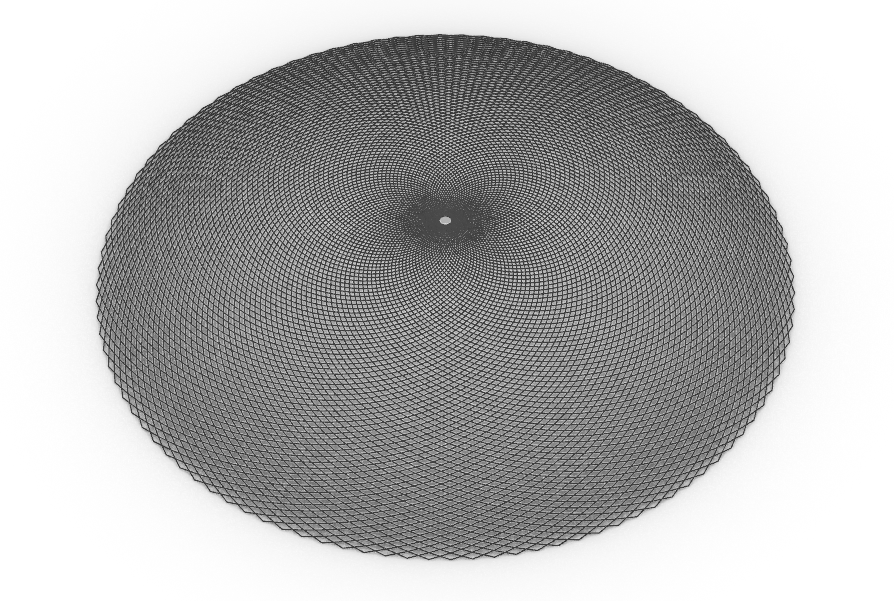}
\caption{\textbf{Case Study 4: Rhombus Dome Grid.} (a) Input prompt: reference image from \emph{AAD}, p. 159 (top-left); (b) Generated 3D model via ChatGPT-4 and Grasshopper Python (top-right); (c, d) Successful variations of the parametric 3D model (middle and bottom).}
\label{fig:8}
\end{figure}

\begin{figure}[!p]
\gridsetup{3.9cm}
\cellrow{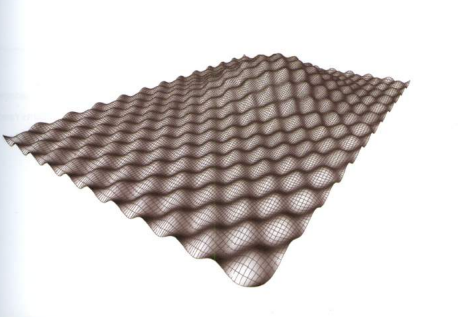}{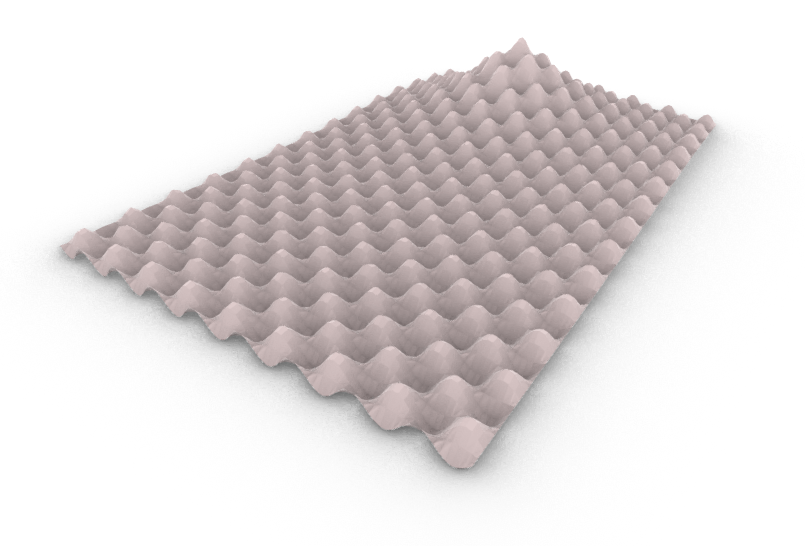}
\cellrow{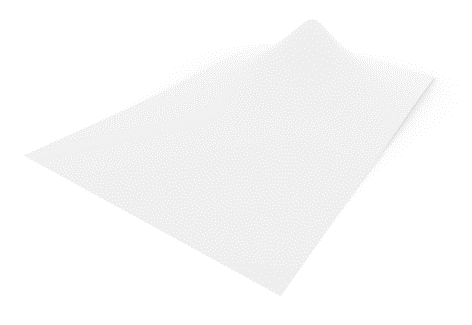}{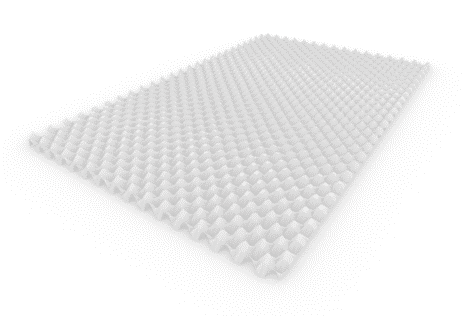}
\cellrow{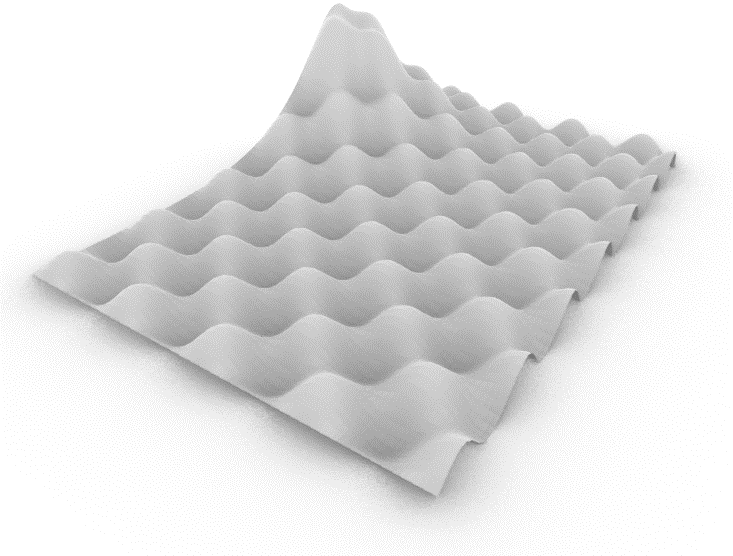}{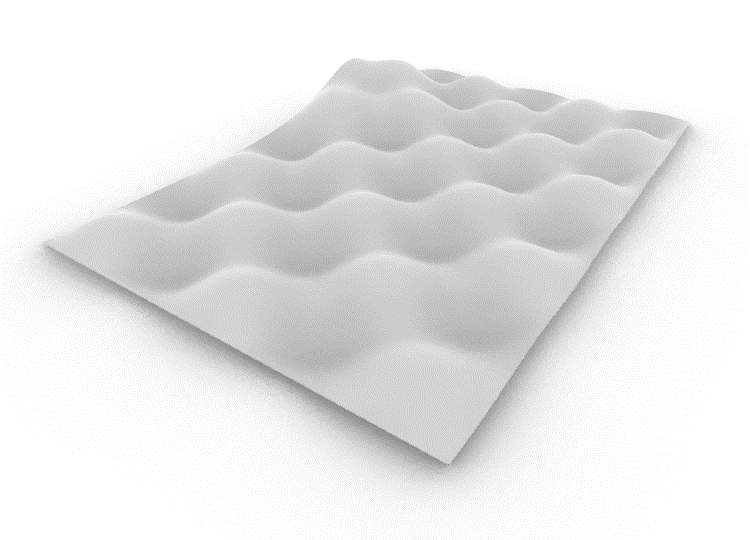}
\caption{\textbf{Case Study 5: Deformed Sine Wave Surface.} (a) Input prompt: reference image from \emph{AAD}, p. 247 (top-left); (b) Generated 3D model via ChatGPT-4 and Grasshopper Python (top-right); (c, d) Successful variations of the parametric 3D model (middle and bottom).}
\label{fig:9}
\end{figure}

\begin{figure}[!p]
\gridsetup{3.9cm}
\cellrow{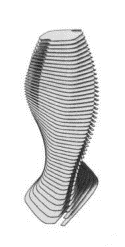}{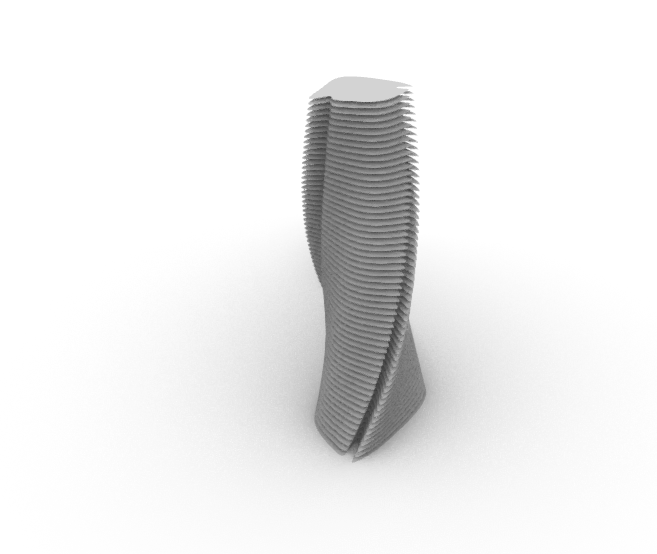}
\cellrow{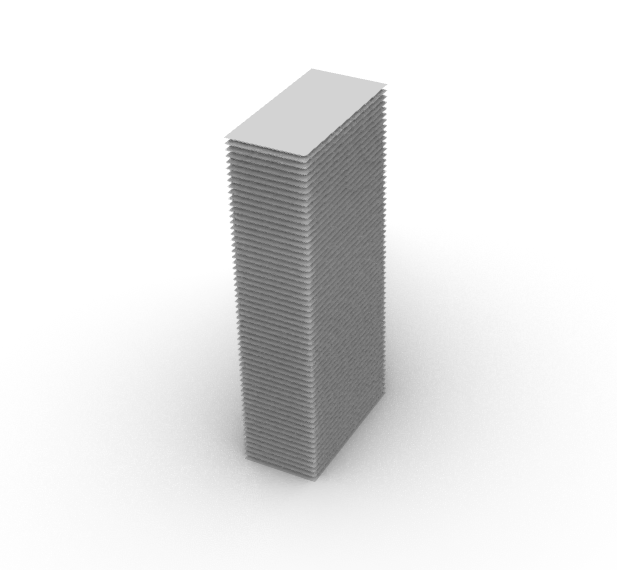}{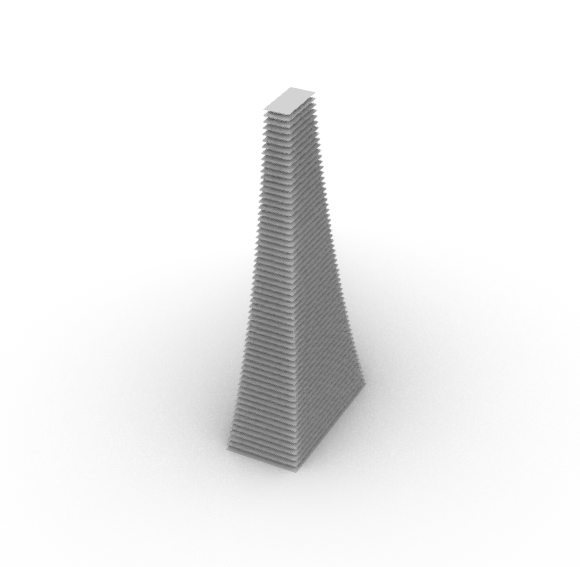}
\cellrow{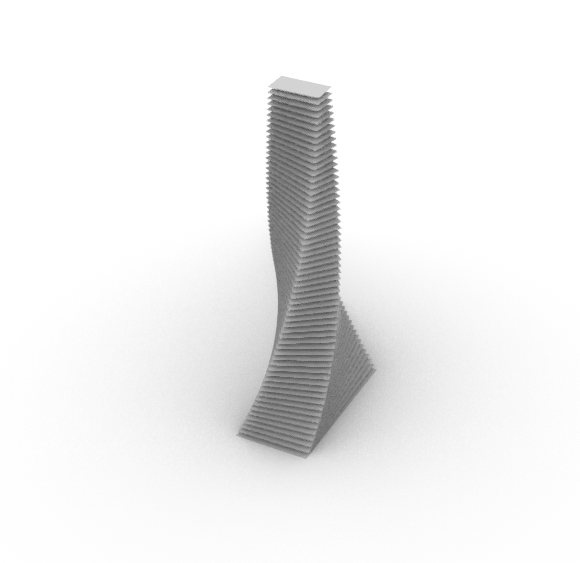}{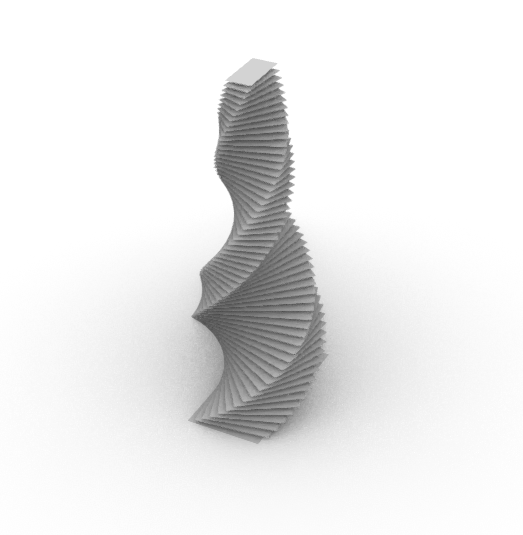}
\caption{\textbf{Case Study 6: Twisted Tower.} (a) Input prompt: reference image from \emph{AAD}, p. 202 (top-left); (b) Generated 3D model via ChatGPT-4 and Grasshopper Python (top-right); (c, d) Successful variations of the parametric 3D model (middle and bottom).}
\label{fig:10}
\end{figure}

\begin{figure}[!p]
\gridsetup{3.9cm}
\cellrow{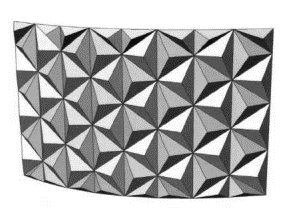}{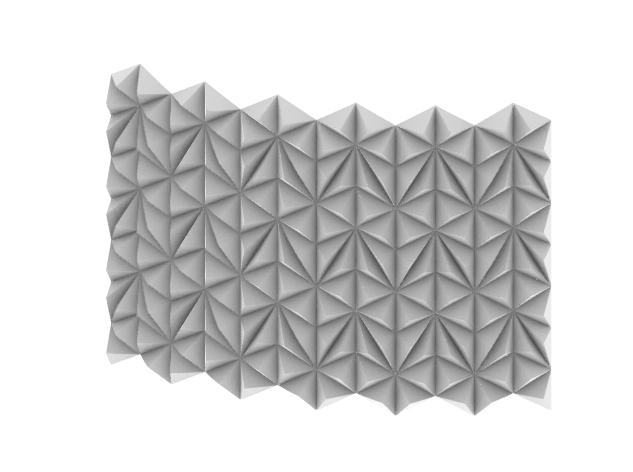}
\cellrow{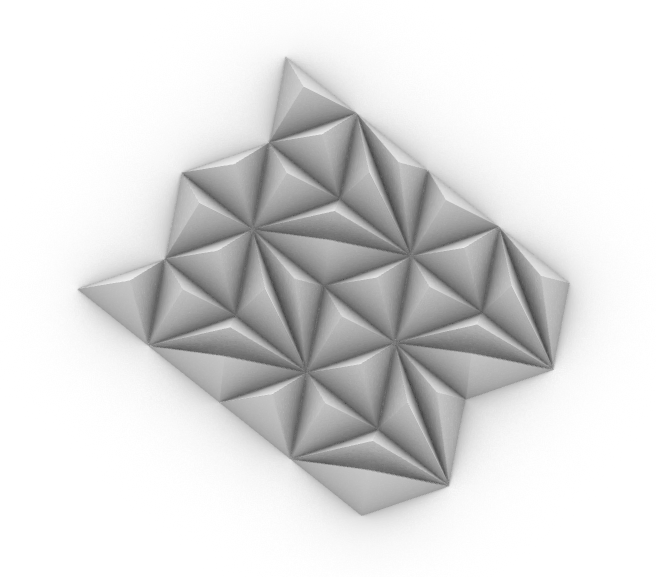}{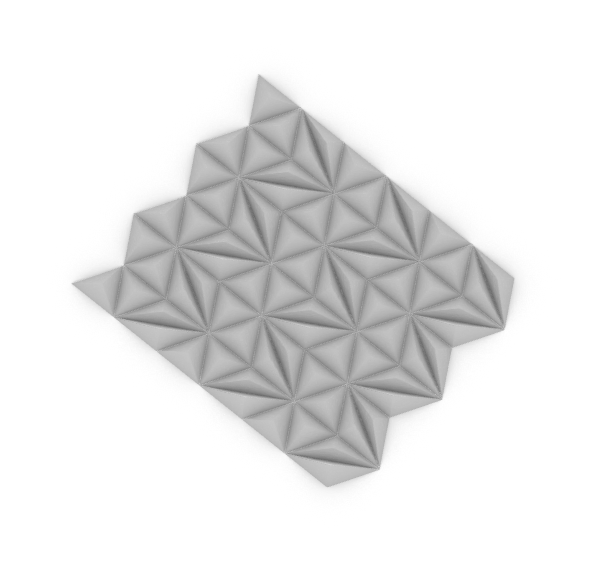}
\cellrow{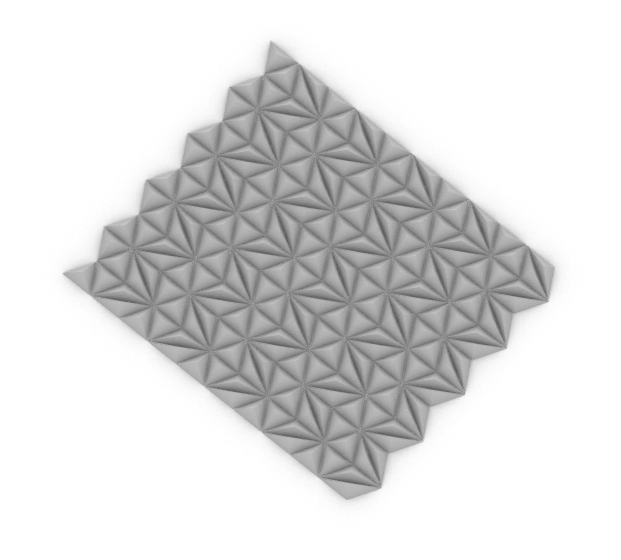}{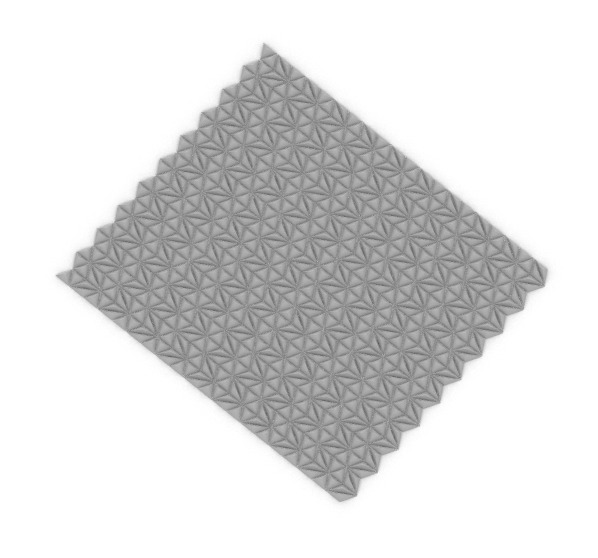}
\caption{\textbf{Case Study 7: Triangular Grid with Pyramid Tessellation.} (a) Input prompt: reference image from \emph{AAD}, p. 269 (top-left); (b) Generated 3D model via ChatGPT-4 and Grasshopper Python (top-right); (c, d) Successful variations of the parametric 3D model (middle and bottom).}
\label{fig:11}
\end{figure}

\begin{figure}[!p]
\gridsetup{3.9cm}
\cellrow{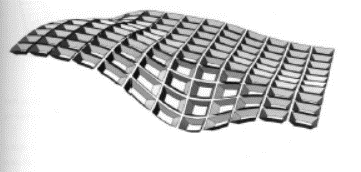}{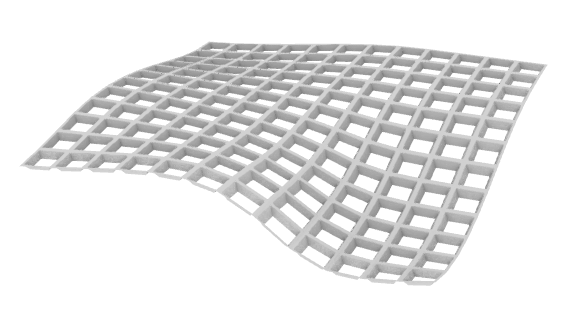}
\cellrow{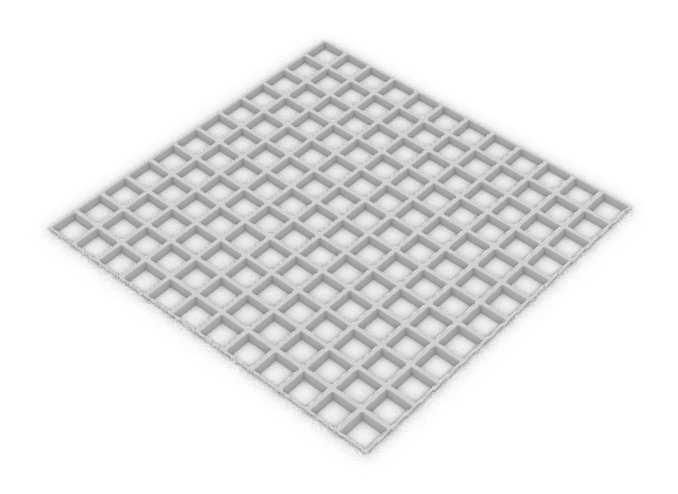}{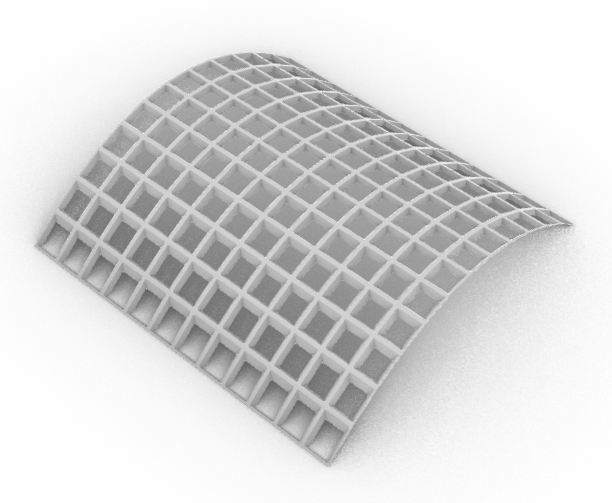}
\cellrow{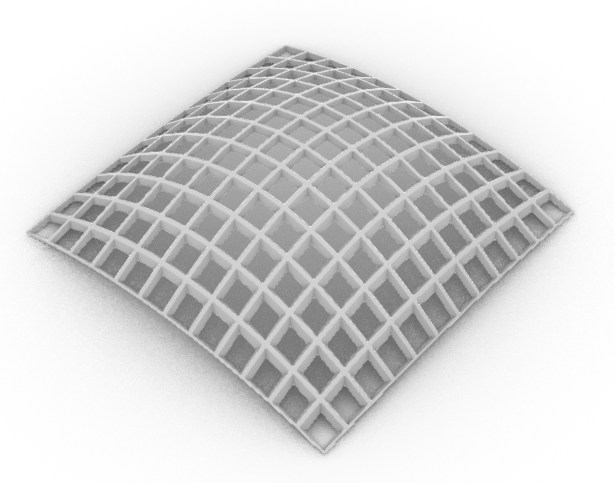}{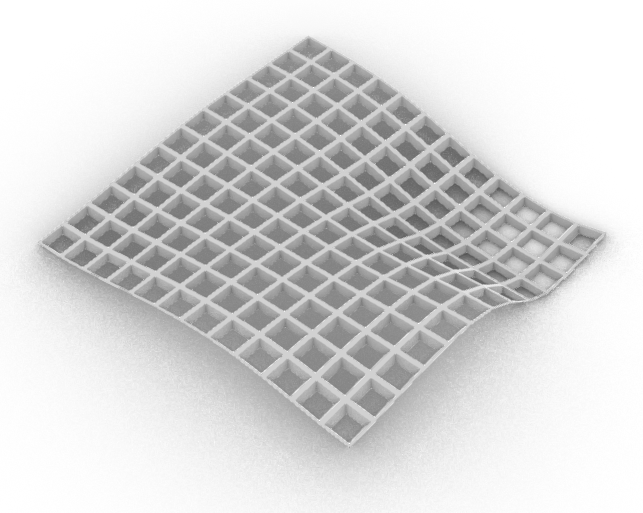}
\caption{\textbf{Case Study 8: Deformed Coffered Grid.} (a) Input prompt: reference image from \emph{AAD}, p. 231 (top-left); (b) Generated 3D model via ChatGPT-4 and Grasshopper Python (top-right); (c, d) Successful variations of the parametric 3D model (middle and bottom).}
\label{fig:12}
\end{figure}

\begin{figure}[!p]
\gridsetup{3.9cm}
\cellrow{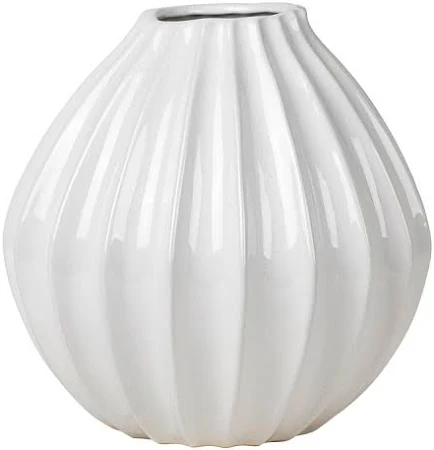}{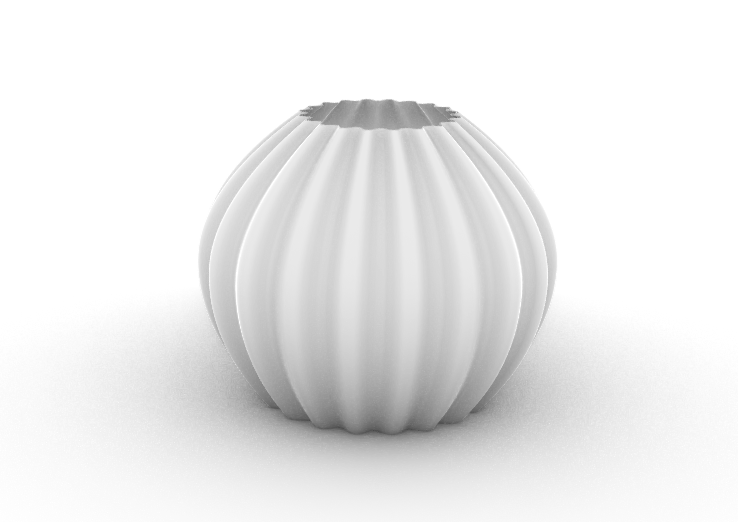}
\cellrow{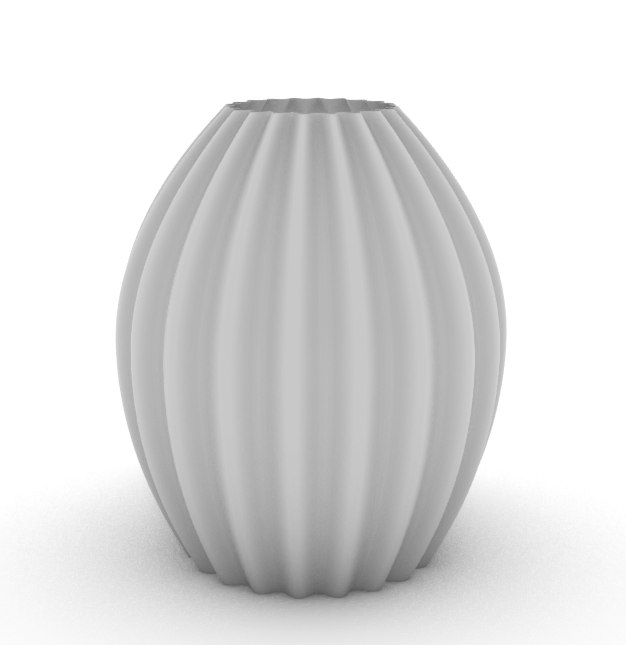}{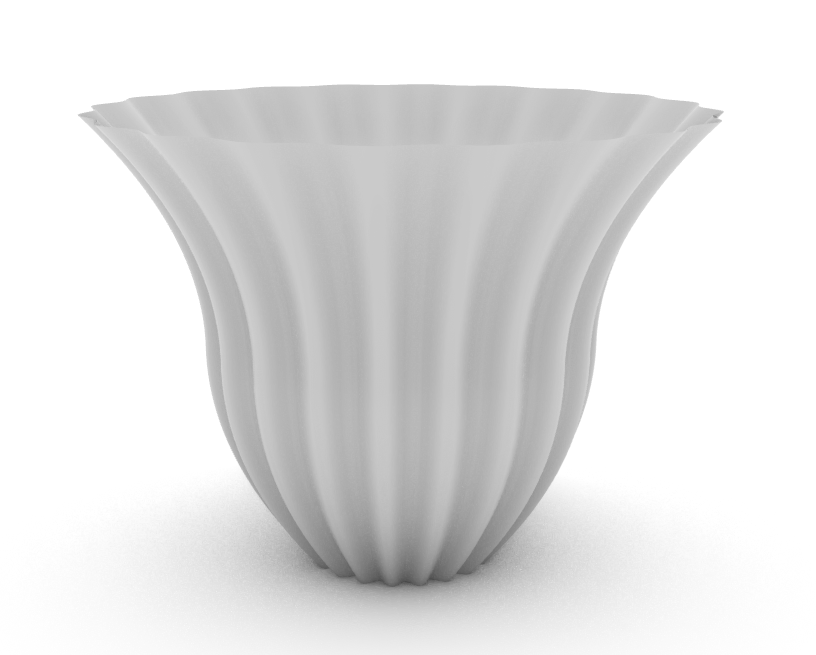}
\cellrow{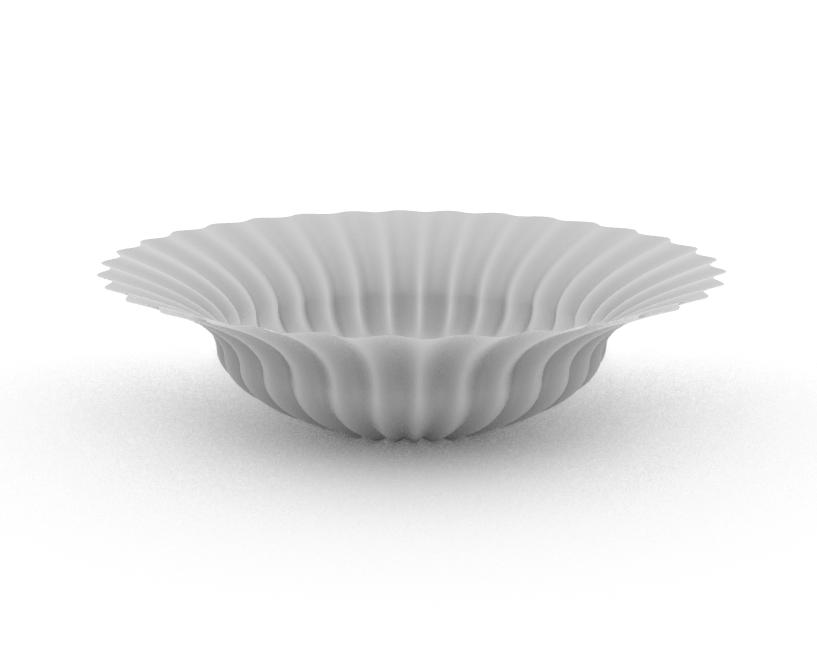}{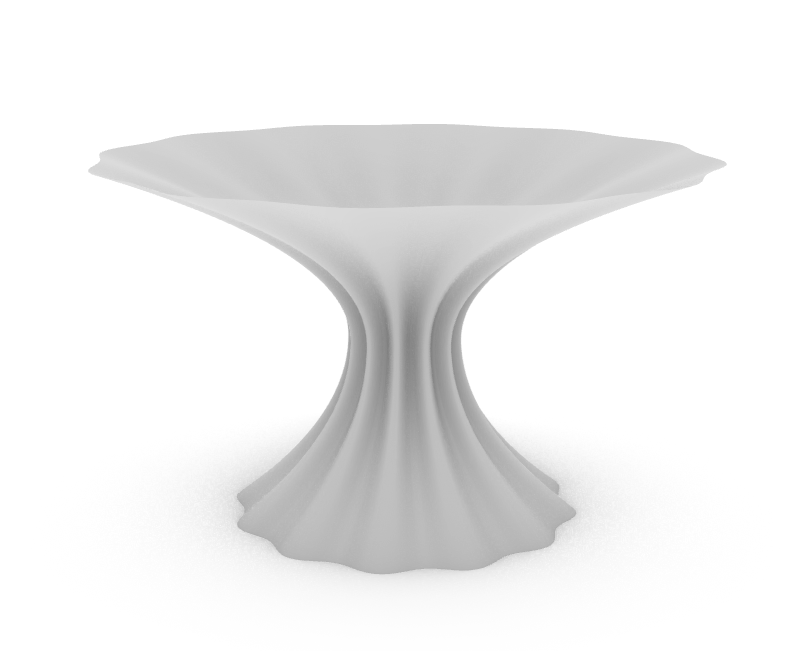}
\caption{\textbf{Case Study 9: Vertical Ribbed Bulb.} (a) Input prompt: vase reference image (top-left); (b) Generated 3D model via ChatGPT-4 and Grasshopper Python (top-right); (c, d) Successful variations of the parametric 3D model (middle and bottom).}
\label{fig:13}
\end{figure}

\begin{figure}[!p]
\gridsetup{3.9cm}
\cellrow{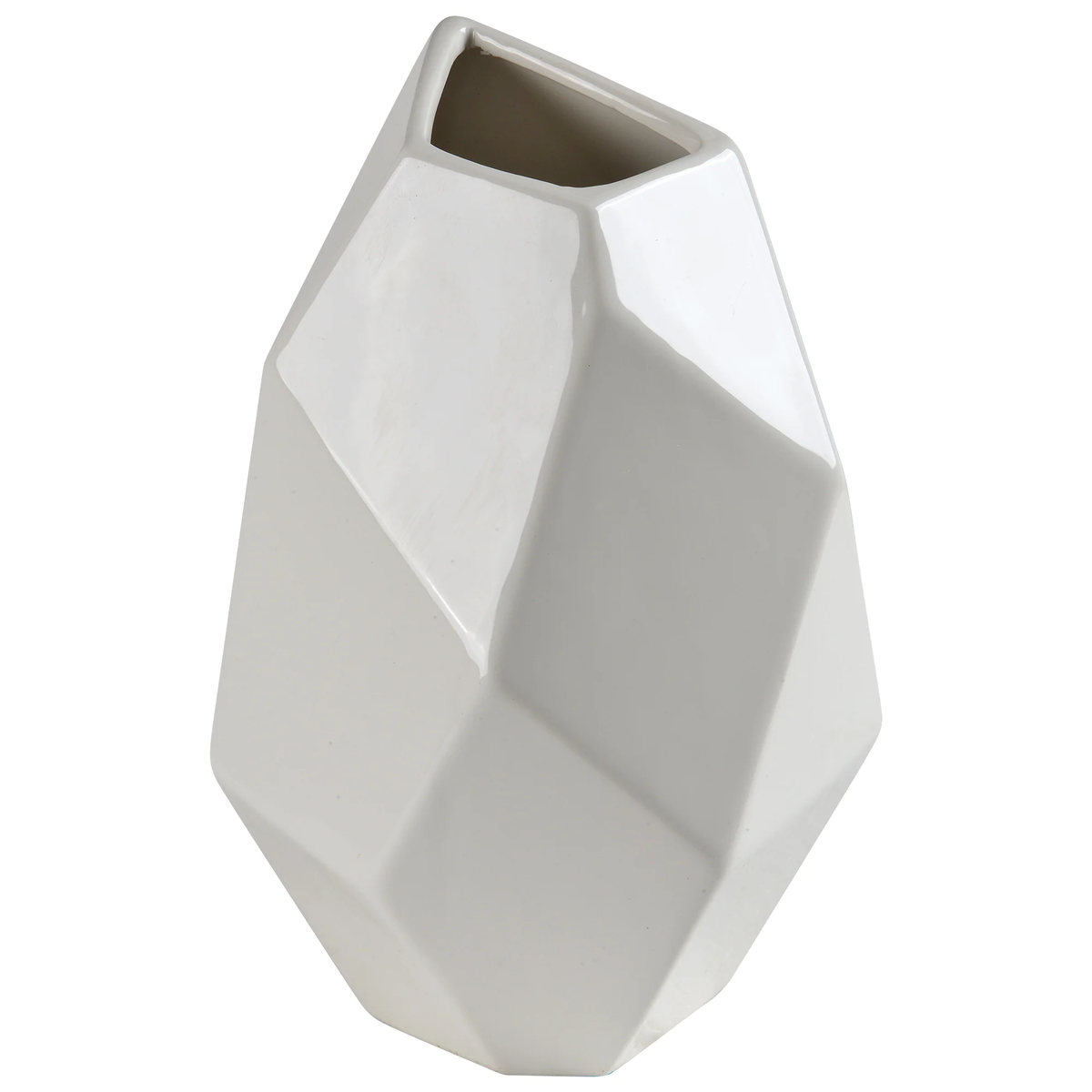}{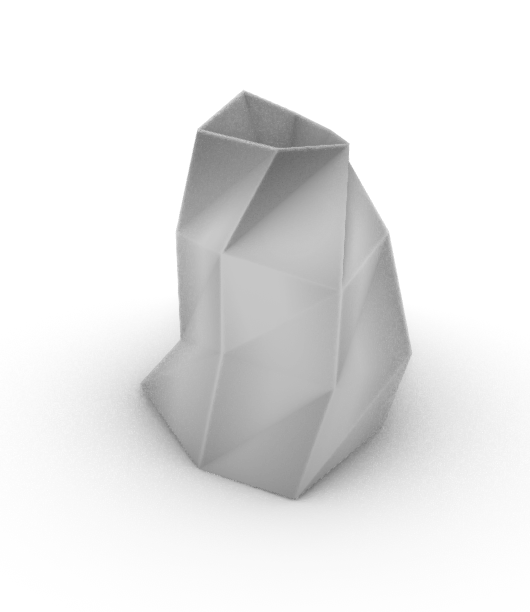}
\cellrow{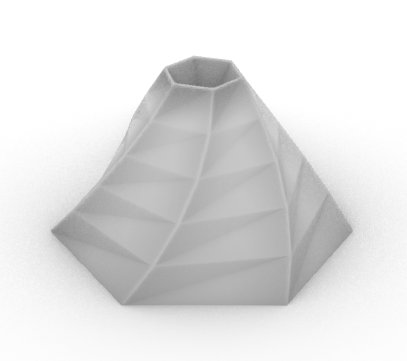}{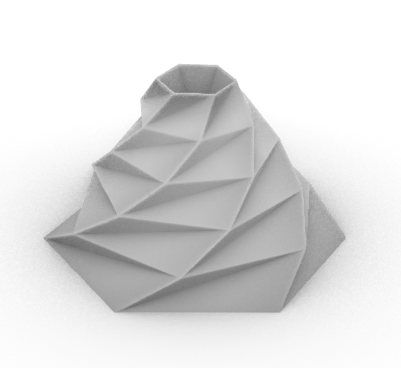}
\cellrow{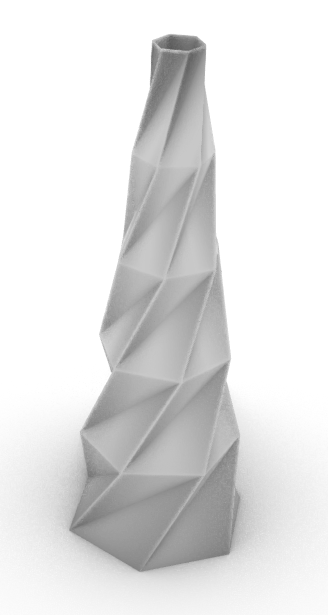}{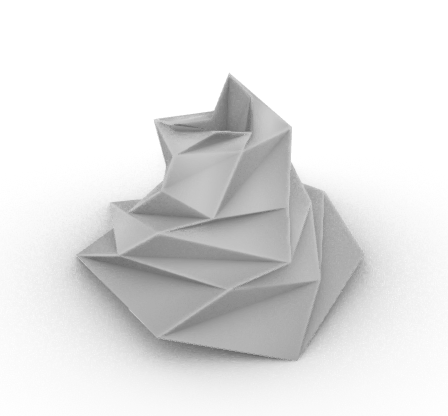}
\caption{\textbf{Case Study 10: Faceted Polyhedron Vase.} (a) Input prompt: vase reference image (top-left); (b) Generated 3D model via ChatGPT-4 and Grasshopper Python (top-right); (c, d) Successful variations of the parametric 3D model (middle and bottom).}
\label{fig:14}
\end{figure}

Each case study explored varying levels of geometric complexity, beginning with an input prompt that combined a reference image and the text directive: \emph{``Recreate this geometry using Python GH for Grasshopper.''} Figures~\ref{fig:5}--\ref{fig:14} present the results of these case studies, showcasing the input image prompts, generated models and successful parametric variations. The models were iteratively refined to ensure alignment with the intended design, usability for parametric adjustments and accuracy relative to the initial image references.

\begin{itemize}
\item \textbf{Case Study 1: Point-Attractor Grid} (Fig.~\ref{fig:5}) and \textbf{Case Study 2: Curve-Attractor Grid} (Fig.~\ref{fig:6}) demonstrated straightforward geometry generation, requiring minimal iterations.
\item \textbf{Case Study 3: Running Bond Tile Pattern} (Fig.~\ref{fig:7}) and \textbf{Case Study 4: Rhombus Dome Grid} (Fig.~\ref{fig:8}) introduced moderate complexity with attractor-based patterns, necessitating additional refinements to resolve scaling and alignment issues.
\item \textbf{Case Study 5: Deformed Sine Wave Surface} (Fig.~\ref{fig:9}) and \textbf{Case Study 6: Twisted Tower} (Fig.~\ref{fig:10}) involved dynamic, non-linear geometries that required chain-of-thought prompting for accurate execution.
\item \textbf{Case Studies 7--8}: Complex grid-based tessellations, such as the \textbf{Triangular Grid with Pyramid Tessellation} (Fig.~\ref{fig:11}) and \textbf{Deformed Coffered Grid} (Fig.~\ref{fig:12}), demanded the most iterations and refinements due to intricate projection logic.
\item \textbf{Case Studies 9--10}: Vase geometries derived from textual descriptions, including the \textbf{Vertical Ribbed Bulb Vase} (Fig.~\ref{fig:13}) and \textbf{Faceted Polyhedron Vase} (Fig.~\ref{fig:14}), highlighted the adaptability of ChatGPT-4 for freeform designs, with high usability scores.
\end{itemize}


\subsection{Metrics and Insights}

\begin{figure}[!t]
\centering
\includegraphics[width=0.86\textwidth]{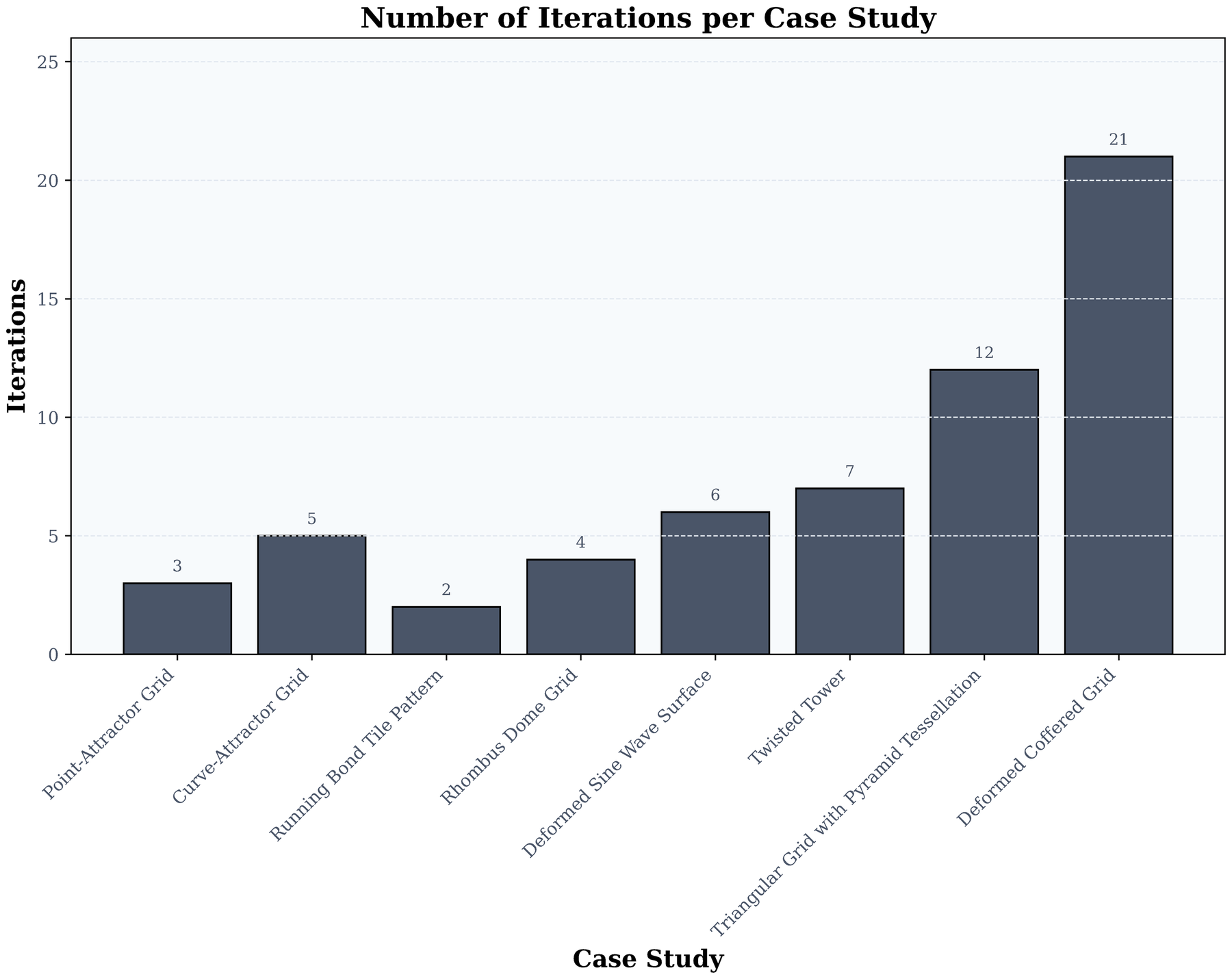}
\caption{Number of generative code iterations required to refine 3D models to match the initial reference image. This plot shows how many times ChatGPT-4 had to regenerate and adjust the code to produce the desired result for each case study.}
\label{fig:15}
\end{figure}

\begin{figure}[!t]
\centering
\includegraphics[width=0.86\textwidth]{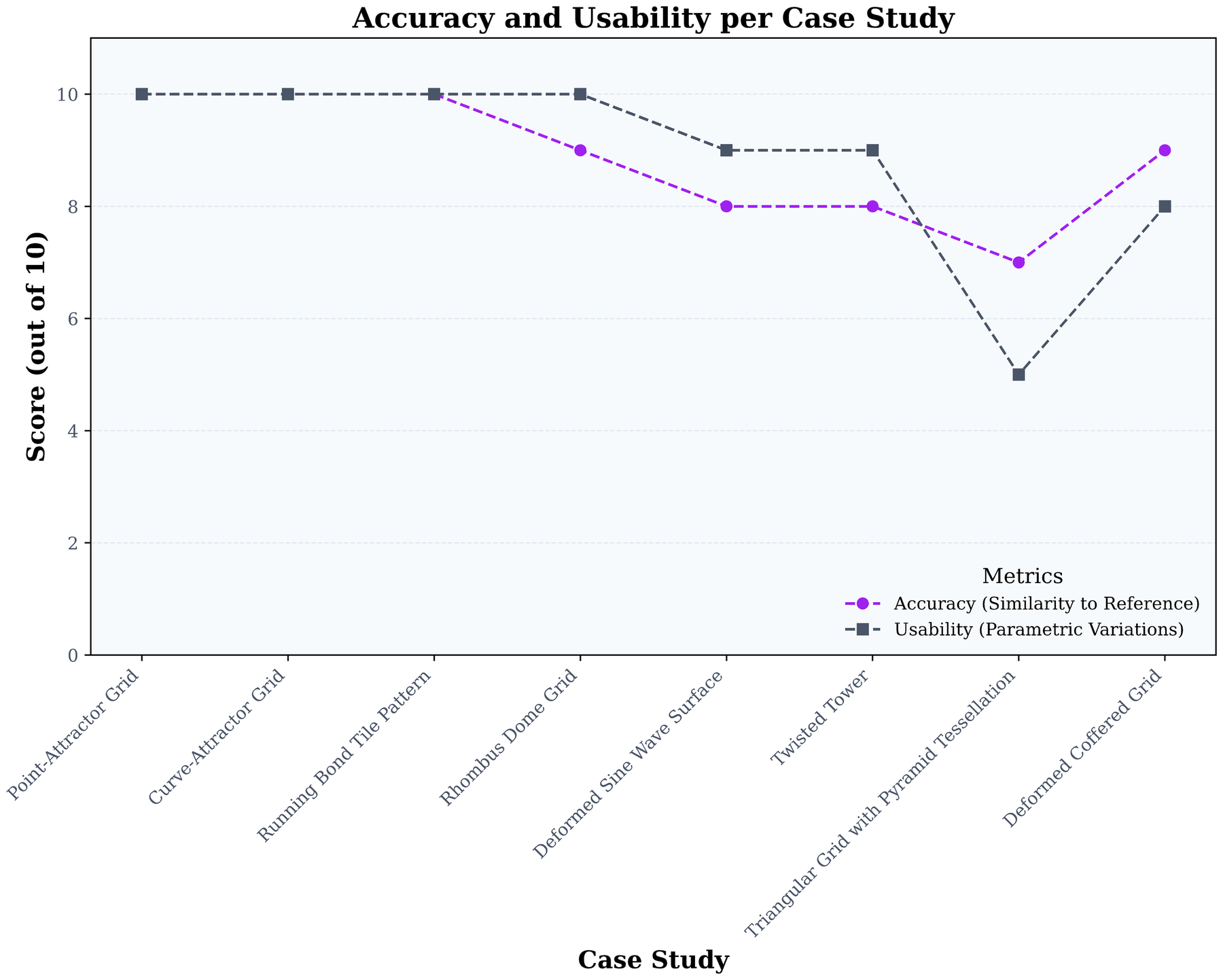}
\caption{The plot illustrates the degree of similarity between each final 3D model and the original reference image (accuracy) and the ease with which the models could be adjusted for different designs (usability)}
\label{fig:16}
\end{figure}

\begin{figure}[!t]
\centering
\includegraphics[width=0.86\textwidth]{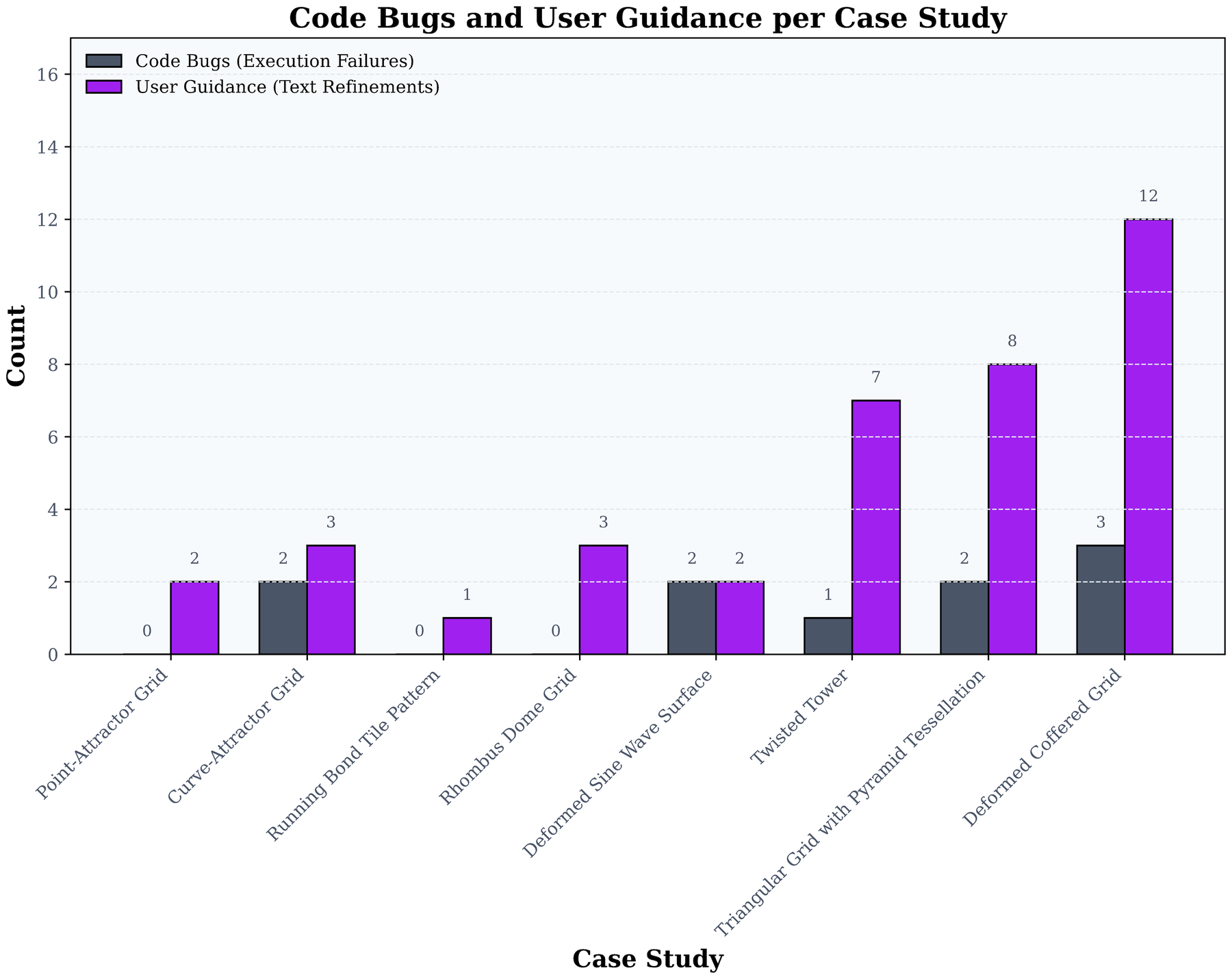}
\caption{Frequency of execution failures (code bugs) and user input refinements needed to align generated models with the intended designs.}
\label{fig:17}
\end{figure}

The results of the case studies, summarized in Figures~\ref{fig:15}--\ref{fig:17}, reflect metrics logged by the author to document observations systematically. These metrics, while not exhaustive, support the \textbf{PromptMorph workflow} as a proof of concept, highlighting its potential for automating the generation of 3D geometry through LLMs.

Figure~\ref{fig:15} depicts the number of generative code iterations required to refine the 3D models to match the initial reference images. The number of iterations reflects how many times ChatGPT-4 had to regenerate the GH Python code based on user feedback or to address bugs in the code until the desired geometry was achieved. The results indicate that simpler geometries required only 2 iterations, whereas more intricate designs demanded up to 21 iterations. This variation highlights the influence of geometric complexity on the refinement process, with simpler cases converging more quickly and complex designs requiring extensive adjustments to resolve nuanced issues.

Figure~\ref{fig:16} illustrates two key metrics: the degree of similarity between the final 3D models and the original reference images (accuracy) and the ease with which the models could provide variations (usability). Accuracy scores varied depending on geometric complexity. Simpler cases perfect accuracy (10/10), while more challenging cases reached lower scores due to prompt misinterpretations. Despite these challenges, usability remained consistently high across all case studies. This reflects the workflow's ability to not only generate accurate representations of geometric principles but also to computationally understand and encode the innate laws and relationships between the sub-elements that constitute each geometry.

Figure~\ref{fig:17} examines the frequency of execution failures (code bugs) and the number of user input refinements required to align the generated models with the intended designs. Execution failures were most common in cases with complex attractor logic or projection calculations. These errors stemmed from logical inconsistencies or syntax issues, resolved through iterative feedback and refinements, with complex designs needing up to 12 adjustments.

\section{Conclusion}

This study introduced the PromptMorph, an exploratory framework designed to test whether LLMs, such as ChatGPT-4, can transform text or image inputs into 3D parametric geometries. Through ten case studies, the results demonstrate that this is indeed possible, providing a proof of concept for this hypothesis. The workflow integrates tools like ChatGPT-4 for generating and refining Python code, Grasshopper as the computational platform for executing the python scripts and Rhino 3D as the modeling environment for visualization of the 3d models.

The case studies validated the ability of LLMs to interpret and encode geometric relationships, producing dynamic and adaptable parametric models without requiring manual coding or visual scripting. The iterative methodology was central to this process, addressing challenges such as initial misinterpretations and logical errors in the generated code. By capturing observations and metrics during these iterations, the workflow demonstrated its effectiveness across a range of geometric complexities.

The workflow showed particular strength in utilizing image-based prompts, which allowed ChatGPT-4 to analyze and encode geometric principles effectively. However, ChatGPT-4's limitations in geometric reasoning mean it relies on designer-driven guidance to refine outputs, especially for complex geometries. This collaboration between AI and designers was essential for resolving issues, aligning the models with the intended designs and improving both their accuracy and adaptability.

These findings underscore the speculative but promising nature of integrating LLMs into parametric design workflows. Despite the challenges, the PromptMorph workflow marks an important step in architectural design. It offers a way to create parametric models through intuitive, AI-driven methods, reducing the need for programming skills and making computational tools more accessible.

\section{Future work}

As pointed out, one of the key limitations of the PromptMorph workflow lies in ChatGPT-4's lack of robust geometric reasoning. While it can generate Python scripts for parametric models, it often struggles with complex relationships between geometric elements, requiring user intervention to guide its outputs. This dependency on iterative refinements, particularly for intricate designs, highlights the need for human expertise to diagnose and correct misinterpretations or logical inconsistencies. Execution failures, such as syntax errors or incorrect logic, further underscore the AI's limitations, especially in handling advanced geometries.

To address these challenges, future work should focus on enhancing the AI's ability to understand and encode geometric relationships. This could involve integrating geometric knowledge into LLMs or developing tools to automate parts of the refinement process, reducing reliance on manual feedback. Additionally, refining prompt engineering techniques tailored to design workflows could improve the accuracy of initial outputs and minimize the number of iterations required.

Expanding the workflow's scalability and testing its application across a wider range of design contexts could provide valuable insights into its adaptability. Rather than focusing solely on abstract geometric forms, applying the workflow to varied but manageable design challenges would help evaluate its versatility. Finally, improving the integration of the PromptMorph workflow into a more unified environment could significantly enhance its usability. Currently, the workflow is scattered across multiple platforms---ChatGPT-4 for generating code, Grasshopper for execution, and Rhino 3D for visualization---making the process fragmented.

These advancements would bridge the gap between AI capabilities and the demands in architectural design, refining computational workflows and advancing the integration of AI into design practice.

\section{Code and Data Availability}

The GHPython scripts, iteration logs and sample outputs used in this study are publicly accessible via the GitHub repository at \url{https://github.com/Stella-Salta/Parametric-3D-Models-AI}. The repository provides documentation on the methodology and metrics.


\begin{thebibliography}{18}

\bibitem{r1} Hegazy, M., Saleh, A.: Evolution of AI role in architectural design: between parametric exploration and machine hallucination. MSA Engineering Journal \textbf{2}, 262--288 (2023). \url{https://doi.org/10.21608/msaeng.2023.291873}

\bibitem{r2} Tellios, A., Koulali, P., Valsamidou, K.I.: Designing Tomorrow: AI and the Future of Architectural Design Process. FORUM A+P Interdisciplinary Journal of Architecture and Built Environment, 22--25 (2023). \url{https://doi.org/10.37199/f40002703}

\bibitem{r3} Wei, L.: AI-Design: Architectural Intelligent Design Approaches Based on AI. DEStech Transactions on Engineering and Technology Research (2018). \url{https://doi.org/10.12783/dtetr/icaen201/28985}

\bibitem{r4} Li, C., Zhang, T., Du, X., Zhang, Y., Xie, H.: Generative AI Models for Different Steps in Architectural Design: A Literature Review. arXiv:2404.01335 (2024). \url{https://doi.org/10.48550/arXiv.2404.01335}

\bibitem{r5} Makatura, L., Foshey, M., Wang, B., Hähnlein, F., Ma, P., Deng, B., Tjandrasuwita, M., Spielberg, A., Owens, C., Chen, P.Y., Zhao, A., Zhu, A., Norton, W., Gu, E., Jacob, J., Li, Y., Schulz, A., Matusik, W.: How Can Large Language Models Help Humans in Design And Manufacturing? Part 2: Synthesizing an End-To-End LLM-Enabled Design and Manufacturing Workflow. Harvard Data Science Review (2024). \url{https://doi.org/10.1162/99608f92.0705d8bd}

\bibitem{r6} Chen, X., Ma, Z., Jiang, X., Jian, Y., Yao, X., Wu, P.: Lumos: AI-driven prompt optimisation tool for assisting conceptual design. Journal of Engineering Design, 1--27 (2024). \url{https://doi.org/10.1080/09544828.2024.2396195}

\bibitem{r7} Ma, K., Grandi, D., McComb, C., Goucher-Lambert, K.: Conceptual Design Generation Using Large Language Models (2023). \url{https://doi.org/10.1115/DETC2023-116838}

\bibitem{r8} Lo, L., Qu, H.: How Good (Or Bad) Are LLMs at Detecting Misleading Visualizations? IEEE Transactions on Visualization and Computer Graphics (2024). \url{https://doi.org/10.1109/TVCG.2024.3456333}

\bibitem{r9} Guan, Y., Wang, D., Chu, Z., Wang, S., Ni, F., Song, R., Zhuang, C.: Intelligent Agents with LLM-based Process Automation (2024). \url{https://doi.org/10.1145/3637528.3671646}

\bibitem{r10} Feng, G., Yan, W.: Text2VP: Generative AI for Visual Programming and Parametric Modeling. arXiv:2407.07732 (2024). \url{https://doi.org/10.48550/arXiv.2407.07732}

\bibitem{r11} Gomez, A., Krus, P., Panarotto, M., Ola, I.: Large language models in complex system design. Proceedings of the Design Society \textbf{4}, 2197--2206 (2024). \url{https://doi.org/10.1017/pds.2024.222}

\bibitem{r12} Food4Rhino, \url{https://www.food4rhino.com/en}, last accessed 2024/10/11.

\bibitem{r13} GHPT, \url{https://www.food4rhino.com/en/app/ghpt}, last accessed 2024/10/11.

\bibitem{r14} ai assistants -- ChatGPT, \url{https://www.food4rhino.com/en/app/ai-assistants-chatgpt}, last accessed 2024/10/11.

\bibitem{r15} Brain, \url{https://www.food4rhino.com/en/app/brain}, last accessed 2024/10/11.

\bibitem{r16} GHScriptGPT, \url{https://www.food4rhino.com/en/app/ghscriptgpt}, last accessed 2024/10/11.

\bibitem{r17} QueryGPT, \url{https://www.food4rhino.com/en/app/querygpt}, last accessed 2024/10/11.

\bibitem{r18} Tedeschi, A., Wirz, F.: AAD -- Algorithms-Aided Design: parametric strategies using Grasshopper. Le Penseur publisher, Brienza (2014)

\end{thebibliography}
\end{document}